\pdfoutput=1
\documentclass[aps,prl,reprint,superscriptaddress,amsmath,amssymb,floatfix,longbibliography]{revtex4-2}

\usepackage{amsthm,dsfont,mathtools}
\let\mathbbm\mathds
\usepackage{tikz,graphicx}
\definecolor{polyblue}{RGB}{81,151,209}
\definecolor{polyorange}{RGB}{238,169,80}
\definecolor{polyedge}{RGB}{27,69,102}
\definecolor{Bittersweet}{HTML}{C04F17}
\usepackage[bookmarksnumbered,colorlinks,plainpages,linktocpage]{hyperref}
\definecolor{Darkgreen}{rgb}{0,0.4,0}
\hypersetup{%
    pdfborder = {0 0 0},
    colorlinks,
    citecolor=blue,
    filecolor=Darkgreen,
    linkcolor=Bittersweet,
    urlcolor=blue}

\newtheorem{theorem}{Theorem}

\newcommand{\Tr}{\operatorname{Tr}}
\newcommand{\Vol}{\operatorname{vol}}
\newcommand{\ii}{\mathrm{i}}

\usepackage{placeins}
\usepackage{comment}
\begin{document}
\title{Polytope Measure of Genuine Multipartite Entanglement}
\author{Masoud Gharahi}
\email{masoud.gharahi@gmail.com}
\email[\protect\newline]{masoud.gharahighahi@uj.edu.pl}
\affiliation{Faculty of Physics, Astronomy and Applied Computer Science, Jagiellonian University, 30-348 Krak\'ow, Poland}
\begin{abstract}
We introduce a polytope measure of genuine multipartite entanglement (GME) for pure $n$-partite states with arbitrary finite local dimensions. All bipartition entropies define a single convex polytope and are recovered exactly as its support values. The $(n-1)$-th root of its volume is positive precisely for GME. Minkowski linearity and the Brunn--Minkowski inequality establish average monotonicity under local operations and classical communication and superadditivity under tensor products grouped by party. Explicit formulas relate the measure to bipartite entanglement entropy and tripartite Heron area, while the polytope volume is a cubic polynomial for four parties and a weighted spanning-tree sum for entanglement networks. For equal local dimensions, the normalized measure equals one precisely on absolutely maximally entangled states. For four qubits, the Higuchi--Sudbery state uniquely maximizes the measure up to local unitaries and party relabeling.
\end{abstract}
\maketitle

\section{Introduction}

Genuine multipartite entanglement (GME) underlies quantum secret sharing \cite{HBB99}, measurement-based quantum computation \cite{RB01}, and entanglement-enhanced metrology \cite{Toth12,HLKSWWPS12}. A pure $n$-partite state is GME if entangled across every nontrivial bipartition \cite{HHHH09,Gharahi24}. A GME measure must vanish exactly on biseparable states and be nonincreasing on average under local operations and classical communication (LOCC) \cite{Vidal00,BF23,MLS25}. The challenge is to compress exponentially many cut values into one number while preserving both properties. A four-qubit Greenberger--Horne--Zeilinger (GHZ) state \cite{GHZ89} and a product of two Bell pairs have identical maximally mixed one-qubit marginals, but only the former is GME.

Existing measures compress these values differently. The three-tangle \cite{CKW00} and its $n$-qubit generalization \cite{WC01} vanish on W states \cite{DVC00}, while global entanglement \cite{MW02} is positive on biseparable states, so none is faithful. The generalized geometric measure \cite{SS10}, the GME concurrence \cite{MCCSGH11}, and the $k$-ME concurrence ($k=2$) \cite{HGY12} are faithful monotones for arbitrary party numbers and local dimensions, but depend only on the weakest cut. The geometric mean of bipartite concurrences \cite{LS22} uses all cuts, but only through a symmetric aggregate. The genuine multiparticle negativity \cite{JMG11} and the genuine multipartite Rains entanglement \cite{MBCLW26} are computable by semidefinite programming; the former vanishes on all positive-partial-transpose mixtures, including some genuinely entangled mixed states. The latent entropy, introduced through an upper bound on the reflected entropy, was reported to be a pure-state entanglement monotone \cite{BMY26}, but it can increase on average under LOCC \cite{Gharahi26Comment}.

Geometric constructions started from the concurrence triangle of three qubits \cite{XE21}, whose area is not an LOCC monotone \cite{GLC23}; related triangle areas are faithful monotones for general tripartite systems \cite{GLWXZLC24}. Beyond three parties, proposals include geometric means of concurrence triangles \cite{JTGFLQ23}, triangle and tetrahedron relations \cite{GJLH22}, four-qubit tetrahedra \cite{GJLF23,XYME24} and quadrilaterals \cite{MMRP24}, and concurrence pyramids for arbitrary multipartite systems \cite{ZMFW24}. The choice of shape poses a difficulty owing to geometric over-flexibility \cite{XYME24}, and no analogous symmetric structure exists beyond four parties \cite{GJLH22}. These figures combine selected cut values or their geometric means; monotonicity is established case by case, and only numerically for the four-qubit tetrahedron \cite{XYME24}. Generality in party numbers and local dimensions is not new \cite{MCCSGH11,LS22,ZMFW24}. What is missing is a canonical convex body that retains every cut value and whose monotonicity follows from one principle valid for all $n$ and local dimensions. Like the algebraic-geometric classifications of Refs.~\cite{Gharahi24,GMO20,GM21}, the entanglement polytopes of Ref.~\cite{WDGC13} classify rather than quantify: they collect compatible local spectra and witness entanglement classes, but do not define a measure.

In this paper, we show that the cut entropies supply such a body. Building on the graph-theoretic entanglement inequalities of Ref.~\cite{Gharahi26}, we use submodularity \cite{Bach13} to construct an entropy base polytope in the sense of Edmonds \cite{Edmonds70}, which is a generalized permutohedron \cite{Postnikov09}. Every cut entropy is a support value of this polytope, which depends Minkowski-linearly on the profile. The cutwise LOCC inequalities imply polytope inclusion, and the Brunn--Minkowski inequality \cite{Gardner02} converts this inclusion into monotonicity on average of the $(n-1)$-th root of its volume. The resulting measure is faithful for arbitrary party numbers and finite local dimensions, extends to mixed states through the convex roof, and is superadditive under tensor products. Explicit formulas relate the measure to bipartite entanglement entropy and tripartite Heron area; the volume is cubic in the seven cut entropies for four parties and proportional to a weighted spanning-tree sum for entanglement networks. The measure distinguishes networks that the minimum-concurrence, geometric-mean concurrence, and concurrence-pyramid measures cannot. Using the recent proof of the Higuchi--Sudbery conjecture \cite{Lewis26}, we establish the Higuchi--Sudbery state \cite{HS00} as the unique four-qubit maximizer up to local unitaries and party relabeling.

\section{The polytope measure}

Let $[n]\coloneqq\{1,\ldots,n\}$ label the parties $A_1,\ldots,A_n$, with $n\geq2$. A nontrivial subset $I$ is a nonempty proper subset of $[n]$. Its complement is denoted by $\bar{I}\coloneqq[n]\setminus I$, and $I\,|\,\bar{I}$ denotes the bipartition into these two groups of parties. For a normalized pure state $|\psi\rangle\in\otimes_{j=1}^n\mathbbm{C}^{d_j}$ with arbitrary finite local dimensions, define the cut entropy
\begin{equation}\label{cut-entropy}
\mathcal{E}_\psi(I)\coloneqq\mathcal{S}(\varrho_I)
=-\Tr\bigl(\varrho_I\log_2\varrho_I\bigr),
\end{equation}
where $\mathcal{E}_\psi(I)$ denotes the bipartite entanglement entropy of $|\psi\rangle$ across the cut $I\,|\,\bar{I}$, given by the von Neumann entropy $\mathcal{S}(\varrho_I)$ of the reduced state $\varrho_I\coloneqq\Tr_{\bar{I}}|\psi\rangle\langle\psi|$ \cite{vonNeumann32}. Purity gives $\mathcal{E}_\psi(I)=\mathcal{E}_\psi(\bar{I})$, with $\mathcal{E}_\psi(\emptyset)=\mathcal{E}_\psi([n])=0$. The cut entropies obey the symmetric submodularity used in the graph-theoretic entanglement inequalities of Ref.~\cite{Gharahi26}. Strong subadditivity \cite{LR73} gives
\begin{equation}\label{submodularity}
\mathcal{E}_\psi(I)+\mathcal{E}_\psi(J)\geq \mathcal{E}_\psi(I\cup J)+\mathcal{E}_\psi(I\cap J).
\end{equation}
The strong marginal entanglement inequality of Ref.~\cite{Gharahi26} bounds the cut entropy by the smaller of the two sums of singleton entropies,
\begin{equation}\label{SMEI}
\mathcal{E}_\psi(I)\leq\min\Bigl\{\sum_{i\in I}\mathcal{E}_\psi(\{i\}),\,
\sum_{i\in\bar{I}}\mathcal{E}_\psi(\{i\})\Bigr\}.
\end{equation}

Associate one real coordinate $x_i$ with each party and impose the zero-sum condition. This gives the $(n-1)$-dimensional Euclidean subspace
\begin{equation}\label{zero-sum-space}
\mathcal{L}_n\coloneqq
\Bigl\{x=(x_1,\ldots,x_n)\in\mathbbm{R}^n:
\sum_{i\in[n]}x_i=0\Bigr\}.
\end{equation}
Write $x(I)\coloneqq\sum_{i\in I}x_i$. Since $x(\bar{I})=-x(I)$ on $\mathcal{L}_n$ and $\mathcal{E}_\psi(\bar{I})=\mathcal{E}_\psi(I)$, the complementary cut bounds combine into the \emph{entropy base polytope}
\begin{equation}\label{polytope}
\mathcal{P}_\psi\coloneqq
\bigl\{x\in\mathcal{L}_n: |x(I)|\leq\mathcal{E}_\psi(I)~~\forall\ \emptyset\neq I\subsetneq[n]\bigr\}.
\end{equation}
Each unordered bipartition requires only one symmetric pair of bounds. The singleton inequalities bound each coordinate, so $\mathcal{P}_\psi$ is compact.

The constraints in Eq.~\eqref{polytope} form a geometric hierarchy. For half-widths $s=(s_1,\ldots,s_n)$ with $s_i\geq0$, the central section of the box $\prod_i[-s_i,s_i]$ by $\mathcal{L}_n$ is
\begin{equation}\label{box-section-set}
\mathcal{Q}(s)\coloneqq\bigl\{x\in\mathcal{L}_n: |x_i|\leq s_i~~\forall\ i\in[n]\bigr\}.
\end{equation}
With $s_i\coloneqq\mathcal{E}_\psi(\{i\})$, the singleton constraints define $\mathcal{Q}_\psi\coloneqq\mathcal{Q}(s)\supseteq\mathcal{P}_\psi$. The maximum of $|x(I)|$ on $\mathcal{Q}_\psi$ equals the right-hand side of Eq.~\eqref{SMEI}. Each remaining constraint can thus remove two opposite caps. The entropy deficit from Eq.~\eqref{SMEI} is the smaller total correlation within the two sides of the cut and determines the Euclidean truncation depth (Appendix~\ref{app:geometric-truncation}). For $n=2,3$, every cut has a singleton side and $\mathcal{P}_\psi=\mathcal{Q}_\psi$; for $n\geq4$, nonsingleton cuts supply additional geometric information.

We define the entropy-based polytope measure by
\begin{equation}\label{volume-measure}
\mathcal{G}_n(\psi)\coloneqq
\bigl(\Vol_{n-1}(\mathcal{P}_\psi)\bigr)^{1/(n-1)}.
\end{equation}
Here $\Vol_{n-1}$ denotes Euclidean volume in $\mathcal{L}_n$, vanishing for lower-dimensional polytopes. The root ensures linear scaling under a common rescaling of the cut entropies.

Two structural relations show that $\mathcal{P}_\psi$ carries more information than the single number $\mathcal{G}_n(\psi)$. Both hold for the polytope $\mathcal{P}(f)$ obtained from Eq.~\eqref{polytope} by replacing $\mathcal{E}_\psi$ with any nonnegative function $f$ on the subsets of $[n]$ that is symmetric, $f(I)=f(\bar{I})$, submodular as in Eq.~\eqref{submodularity}, and satisfies $f(\emptyset)=f([n])=0$. Cut-entropy profiles and their probability-weighted averages are functions of this type. First, every cut value is a value of the support function $h_{\mathcal{P}(f)}(z)\coloneqq\max_{x\in\mathcal{P}(f)}\langle z,x\rangle$, $z\in\mathbbm{R}^n$, evaluated at the indicator vector $\mathbf{1}_I$ of $I$,
\begin{equation}\label{cut-support}
h_{\mathcal{P}(f)}(\mathbf{1}_I)=\max_{x\in\mathcal{P}(f)}x(I)=f(I).
\end{equation}
We refer to this property as cut support. By central symmetry every bound in Eq.~\eqref{polytope} is attained, and $\mathcal{P}_\psi$ determines the complete cut profile $\mathcal{E}_\psi$, although its volume alone does not. Second, for subsets $A,B\subseteq\mathcal{L}_n$ and $a,b\geq0$, define the weighted Minkowski sum $aA+bB\coloneqq\{ax+by:x\in A,\,y\in B\}$. For any two functions $f$ and $g$ of the above type,
\begin{equation}\label{minkowski-sum}
\mathcal{P}(af+bg)=a\mathcal{P}(f)+b\mathcal{P}(g)
\qquad (a,b\geq0).
\end{equation}
The inclusion $\supseteq$ follows directly from the slab inequalities, whereas the reverse inclusion uses submodularity. Appendix~\ref{app:volume} proves both relations through the greedy vertices of $\mathcal{P}(f)$ and gives a finite algorithm for the volume.

Equation~\eqref{minkowski-sum} governs independent resources. When two states $\psi$ and $\varphi$ share the same party labels and tensor factors with the same label are grouped, entropy additivity on each cut gives $\mathcal{P}_{\psi\otimes\varphi}=\mathcal{P}_\psi+\mathcal{P}_\varphi$. The Brunn--Minkowski inequality \cite{Gardner02} then yields
\begin{equation}\label{tensor-products}
\mathcal{G}_n(\psi\otimes\varphi)\geq\mathcal{G}_n(\psi)+\mathcal{G}_n(\varphi).
\end{equation}
For two GME pure states, equality holds precisely when their cut profiles are proportional, by the equality condition for Brunn--Minkowski \cite{Gardner02}, central symmetry, and Eq.~\eqref{cut-support}.

\section{LOCC monotonicity and the convex roof}

Under LOCC, the entropy across each bipartition is nonincreasing on average. The slab form of Eq.~\eqref{polytope} turns these cutwise inequalities into an inclusion of polytopes, and the Brunn--Minkowski inequality turns this inclusion into monotonicity of the measure.

\begin{theorem}\label{thm:gme}
For every $n\geq2$ and all finite local dimensions, $\mathcal{G}_n(\psi)$ is a faithful pure-state GME monotone under LOCC. It is invariant under local unitaries and party relabeling.
\end{theorem}
\begin{proof}
Local unitaries preserve the cut entropies, and relabeling the parties permutes the coordinates isometrically. A pure state is biseparable exactly when some nontrivial cut has zero entropy. Its polytope then lies in the proper hyperplane $x(I)=0$ of $\mathcal{L}_n$. When all cut entropies are positive, all nontrivial slab inequalities are strict at the origin and the polytope has positive volume. For monotonicity, let $\{p_\mu,|\psi_\mu\rangle\}$ be a pure-state ensemble obtained from $|\psi\rangle$ by LOCC. Monotonicity on average requires that the probability-weighted mean of the output values be bounded by the input value. The argument has three steps. (i) \emph{Cut entropies decrease on average.} An $n$-partite LOCC protocol is also bipartite LOCC across each fixed cut, so $\mathcal{E}_\psi(I)\geq\sum_\mu p_\mu \mathcal{E}_{\psi_\mu}(I)$ \cite{Vidal00}. For a single local instrument this follows from entropy concavity on the side opposite the instrument, and the inequality iterates over rounds. (ii) \emph{Polytopes shrink on average.} If $x_\mu\in\mathcal{P}_{\psi_\mu}$ for every $\mu$, then $\bigl|\sum_\mu p_\mu x_\mu(I)\bigr|\leq\sum_\mu p_\mu\mathcal{E}_{\psi_\mu}(I)\leq\mathcal{E}_\psi(I)$ for every cut, hence
\begin{equation}\label{locc-inclusion}
\sum_\mu p_\mu\mathcal{P}_{\psi_\mu}
\subseteq\mathcal{P}_\psi.
\end{equation}
(iii) \emph{The measure decreases on average.} Taking volume roots in Eq.~\eqref{locc-inclusion} and applying the Brunn--Minkowski inequality \cite{Gardner02} yields
\begin{equation}\label{average-locc}
\mathcal{G}_n(\psi)\geq\sum_\mu p_\mu\mathcal{G}_n(\psi_\mu). \qedhere
\end{equation}
\end{proof}

For a single-party instrument with pure conditional outputs that preserves local dimensions, applied to a GME pure state, equality in Eq.~\eqref{average-locc} holds exactly when every branch of positive probability differs from the input by a unitary on the measured party. The proof uses only two properties of the cut entropies, average monotonicity under LOCC and vanishing exactly on product cuts; replacing the cut entropies by the squared concurrences $2(1-\Tr\varrho_I^2)$~\cite{RBCHM01} therefore gives another faithful volume monotone, whose cut values are measurable by swap tests on two copies~\cite{EAOHHK02}, at the cost of cut support and Minkowski additivity. Appendix~\ref{app:convex-roof} proves both statements.

Following Uhlmann's convex-roof construction \cite{Uhlmann10}, extend the measure to a mixed state $\varrho$ by minimizing the mean pure-state value over its pure decompositions,
\begin{equation}\label{convex-roof}
\mathcal{G}_n(\varrho)\coloneqq
\min_{\{p_\mu,|\psi_\mu\rangle\}}
\sum_\mu p_\mu\mathcal{G}_n(\psi_\mu),
\end{equation}
where the minimum is over pure-state decompositions of $\varrho$ and is attained in finite dimensions (Appendix~\ref{app:convex-roof}). Applying LOCC to a minimizing ensemble and using Eq.~\eqref{average-locc} proves mixed-state average monotonicity. Attainment and pure-state faithfulness imply that $\mathcal{G}_n(\varrho)=0$ exactly for mixtures of biseparable pure states, possibly across different cuts. Conversely, if the range of $\varrho$ lies in a genuinely entangled subspace, such as the span of the $n$-qubit Dicke states with $1\leq k\leq n-1$~\cite{GM25}, every state in its pure decompositions is GME, and compactness gives $\mathcal{G}_n(\varrho)\geq\min_\psi\mathcal{G}_n(\psi)>0$, with the minimum over unit vectors of that subspace.

Appendix~\ref{app:locc-example} gives an explicit local filter on a W-state family: the successful branch can increase the measure, while the probability-weighted average decreases.

\section{Explicit volumes}

\paragraph*{Bipartite and tripartite.}
For two and three parties, the volume reduces to familiar quantities. For two parties, $\mathcal{P}_\psi$ is the segment $\{(\xi,-\xi):|\xi|\leq\mathcal{S}(\varrho_1)\}$, so
\begin{equation}\label{bipartite-measure}
\mathcal{G}_2(\psi)=2\sqrt2\,\mathcal{S}(\varrho_1),
\end{equation}
the entropy of entanglement up to a universal factor. For three parties, $\mathcal{P}_\psi=\mathcal{Q}_\psi$ is a planar section of a box, and its area depends only on the singleton entropies. With $T\coloneqq\sum_{i=1}^3 s_i$,
\begin{equation}\label{tripartite-measure}
\mathcal{G}_3(\psi)^2=\sqrt3\,\Bigl(T^2-2\sum_{i=1}^3 s_i^2\Bigr).
\end{equation}
This is $16\sqrt3$ times the squared Heron area of the triangle with side lengths $\sqrt{s_i}$, which relates the measure to the concurrence triangles of Refs.~\cite{XE21,GLWXZLC24}. For $|\mathrm{GHZ}_3\rangle=\tfrac{1}{\sqrt{2}}(|000\rangle+|111\rangle)$, every cut entropy equals one bit, and $\mathcal{P}_{\mathrm{GHZ}_3}$ is the regular hexagon whose vertices are the permutations of $(1,0,-1)$, with area $3\sqrt3$.

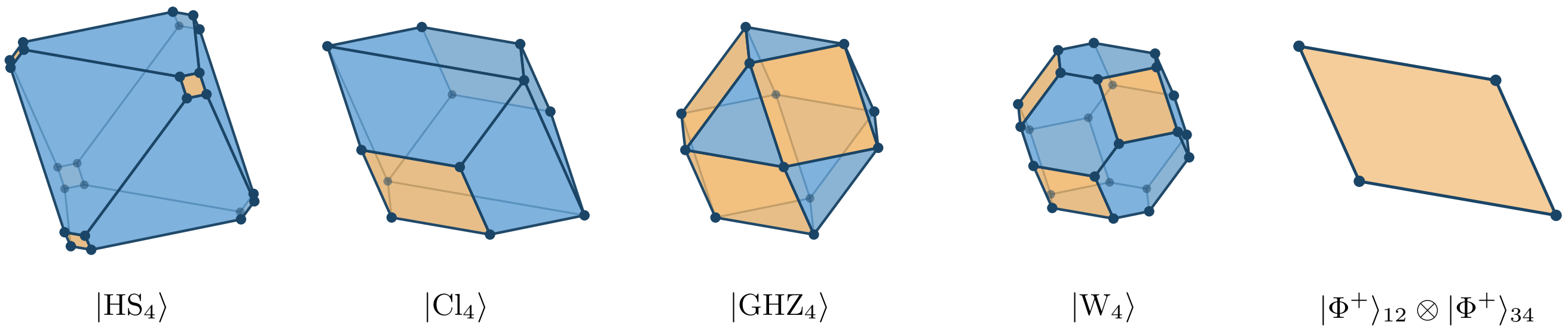
\begin{figure*}[t]
\centering
\definecolor{polyblue}{RGB}{81,151,209}
\definecolor{polyorange}{RGB}{238,169,80}
\definecolor{polyedge}{RGB}{27,69,102}
\resizebox{\textwidth}{!}{%
\begin{tikzpicture}[
  x=1cm,y=1cm,line join=round,line cap=round,
  rear/.style={fill opacity=.21,draw=polyedge,
    draw opacity=.41,line width=.56pt},
  front/.style={fill opacity=.66,draw=polyedge,
    draw opacity=.96,line width=.78pt},
  sheet/.style={fill opacity=.58,draw=polyedge,line width=.9pt}
]
\path[use as bounding box] (0,0) rectangle (17.00,3.32);
\begin{scope}[shift={(1.700,1.92)}]
\path[rear,fill=polyorange] (-0.7818,-0.3830) -- (-0.5759,-0.3412) -- (-0.5017,-0.5673) -- (-0.7075,-0.6091) -- cycle;
\path[rear,fill=polyblue] (1.1354,-0.8508) -- (-0.5017,-0.5673) -- (-0.5759,-0.3412) -- (0.4940,1.1022) -- (0.7084,1.0651) -- (1.2755,-0.6618) -- cycle;
\path[rear,fill=polyorange] (0.6426,1.2122) -- (0.7084,1.0651) -- (0.4940,1.1022) -- (0.4283,1.2494) -- cycle;
\path[rear,fill=polyblue] (-1.1439,0.9297) -- (0.4283,1.2494) -- (0.4940,1.1022) -- (-0.5759,-0.3412) -- (-0.7818,-0.3830) -- (-1.2840,0.7407) -- cycle;
\path[rear,fill=polyorange] (1.2755,-0.6618) -- (1.2840,-0.7407) -- (1.1439,-0.9297) -- (1.1354,-0.8508) -- cycle;
\path[rear,fill=polyblue] (-0.5017,-0.5673) -- (1.1354,-0.8508) -- (1.1439,-0.9297) -- (-0.4283,-1.2494) -- (-0.6426,-1.2122) -- (-0.7075,-0.6091) -- cycle;
\path[rear,fill=polyblue] (-0.7084,-1.0651) -- (-1.2755,0.6618) -- (-1.2840,0.7407) -- (-0.7818,-0.3830) -- (-0.7075,-0.6091) -- (-0.6426,-1.2122) -- cycle;
\path[front,fill=polyblue] (0.6426,1.2122) -- (0.7075,0.6091) -- (0.7818,0.3830) -- (1.2840,-0.7407) -- (1.2755,-0.6618) -- (0.7084,1.0651) -- cycle;
\path[front,fill=polyblue] (-1.1354,0.8508) -- (0.5017,0.5673) -- (0.7075,0.6091) -- (0.6426,1.2122) -- (0.4283,1.2494) -- (-1.1439,0.9297) -- cycle;
\path[front,fill=polyorange] (-1.1354,0.8508) -- (-1.1439,0.9297) -- (-1.2840,0.7407) -- (-1.2755,0.6618) -- cycle;
\path[front,fill=polyblue] (0.5759,0.3412) -- (-0.4940,-1.1022) -- (-0.4283,-1.2494) -- (1.1439,-0.9297) -- (1.2840,-0.7407) -- (0.7818,0.3830) -- cycle;
\path[front,fill=polyorange] (-0.4283,-1.2494) -- (-0.4940,-1.1022) -- (-0.7084,-1.0651) -- (-0.6426,-1.2122) -- cycle;
\path[front,fill=polyblue] (0.5017,0.5673) -- (-1.1354,0.8508) -- (-1.2755,0.6618) -- (-0.7084,-1.0651) -- (-0.4940,-1.1022) -- (0.5759,0.3412) -- cycle;
\path[front,fill=polyorange] (0.7818,0.3830) -- (0.7075,0.6091) -- (0.5017,0.5673) -- (0.5759,0.3412) -- cycle;
\foreach \p in {(0.4940,1.1022),(1.1354,-0.8508),(-0.5759,-0.3412),(-0.5017,-0.5673),(-0.7818,-0.3830),(-0.7075,-0.6091)}
  \fill[polyedge,opacity=.5] \p circle[radius=1.30pt];
\foreach \p in {(0.6426,1.2122),(0.7084,1.0651),(0.7075,0.6091),(1.2755,-0.6618),(0.7818,0.3830),(1.2840,-0.7407),(0.4283,1.2494),(0.5017,0.5673),(0.5759,0.3412),(1.1439,-0.9297),(-1.1439,0.9297),(-1.1354,0.8508),(-0.4940,-1.1022),(-0.4283,-1.2494),(-1.2840,0.7407),(-1.2755,0.6618),(-0.7084,-1.0651),(-0.6426,-1.2122)}
  \fill[polyedge] \p circle[radius=1.55pt];
\node[font=\small,anchor=north] at (0,-1.58) {$\lvert\mathrm{HS}_4\rangle$};
\end{scope}
\begin{scope}[shift={(5.100,1.92)}]
\path[rear,fill=polyblue] (-0.7160,-0.5302) -- (-0.0409,0.3805) -- (0.9919,0.2017) -- (1.3497,-0.8879) -- cycle;
\path[rear,fill=polyblue] (-0.7160,-0.5302) -- (-1.3497,0.8879) -- (-0.3578,1.0895) -- (-0.0409,0.3805) -- cycle;
\path[rear,fill=polyblue] (-0.7160,-0.5302) -- (1.3497,-0.8879) -- (0.3578,-1.0895) -- (-0.6751,-0.9107) -- cycle;
\path[rear,fill=polyorange] (0.6751,0.9107) -- (0.9919,0.2017) -- (-0.0409,0.3805) -- (-0.3578,1.0895) -- cycle;
\path[rear,fill=polyblue] (-1.3497,0.8879) -- (-0.7160,-0.5302) -- (-0.6751,-0.9107) -- (-0.9919,-0.2017) -- cycle;
\path[front,fill=polyblue] (0.7160,0.5302) -- (1.3497,-0.8879) -- (0.9919,0.2017) -- (0.6751,0.9107) -- cycle;
\path[front,fill=polyorange] (0.3578,-1.0895) -- (0.0409,-0.3805) -- (-0.9919,-0.2017) -- (-0.6751,-0.9107) -- cycle;
\path[front,fill=polyblue] (-0.3578,1.0895) -- (-1.3497,0.8879) -- (0.7160,0.5302) -- (0.6751,0.9107) -- cycle;
\path[front,fill=polyblue] (1.3497,-0.8879) -- (0.7160,0.5302) -- (0.0409,-0.3805) -- (0.3578,-1.0895) -- cycle;
\path[front,fill=polyblue] (0.7160,0.5302) -- (-1.3497,0.8879) -- (-0.9919,-0.2017) -- (0.0409,-0.3805) -- cycle;
\foreach \p in {(-0.0409,0.3805),(-0.7160,-0.5302)}
  \fill[polyedge,opacity=.5] \p circle[radius=1.30pt];
\foreach \p in {(0.6751,0.9107),(0.9919,0.2017),(0.7160,0.5302),(1.3497,-0.8879),(-0.3578,1.0895),(0.0409,-0.3805),(0.3578,-1.0895),(-1.3497,0.8879),(-0.9919,-0.2017),(-0.6751,-0.9107)}
  \fill[polyedge] \p circle[radius=1.55pt];
\node[font=\small,anchor=north] at (0,-1.58) {$\lvert\mathrm{Cl}_4\rangle$};
\end{scope}
\begin{scope}[shift={(8.500,1.92)}]
\path[rear,fill=polyblue] (-0.0409,0.3805) -- (0.9919,0.2017) -- (0.3169,-0.7090) -- cycle;
\path[rear,fill=polyorange] (-1.0329,0.1789) -- (-0.0409,0.3805) -- (0.3169,-0.7090) -- (-0.6751,-0.9107) -- cycle;
\path[rear,fill=polyblue] (-0.3578,1.0895) -- (-0.0409,0.3805) -- (-1.0329,0.1789) -- cycle;
\path[rear,fill=polyorange] (0.6751,0.9107) -- (0.9919,0.2017) -- (-0.0409,0.3805) -- (-0.3578,1.0895) -- cycle;
\path[rear,fill=polyblue] (0.3169,-0.7090) -- (0.3578,-1.0895) -- (-0.6751,-0.9107) -- cycle;
\path[rear,fill=polyorange] (0.3169,-0.7090) -- (0.9919,0.2017) -- (1.0329,-0.1789) -- (0.3578,-1.0895) -- cycle;
\path[rear,fill=polyblue] (-0.9919,-0.2017) -- (-1.0329,0.1789) -- (-0.6751,-0.9107) -- cycle;
\path[front,fill=polyblue] (0.9919,0.2017) -- (0.6751,0.9107) -- (1.0329,-0.1789) -- cycle;
\path[front,fill=polyorange] (-0.3578,1.0895) -- (-1.0329,0.1789) -- (-0.9919,-0.2017) -- (-0.3169,0.7090) -- cycle;
\path[front,fill=polyblue] (0.6751,0.9107) -- (-0.3578,1.0895) -- (-0.3169,0.7090) -- cycle;
\path[front,fill=polyorange] (0.3578,-1.0895) -- (0.0409,-0.3805) -- (-0.9919,-0.2017) -- (-0.6751,-0.9107) -- cycle;
\path[front,fill=polyblue] (1.0329,-0.1789) -- (0.0409,-0.3805) -- (0.3578,-1.0895) -- cycle;
\path[front,fill=polyorange] (0.6751,0.9107) -- (-0.3169,0.7090) -- (0.0409,-0.3805) -- (1.0329,-0.1789) -- cycle;
\path[front,fill=polyblue] (0.0409,-0.3805) -- (-0.3169,0.7090) -- (-0.9919,-0.2017) -- cycle;
\foreach \p in {(-0.0409,0.3805),(0.3169,-0.7090)}
  \fill[polyedge,opacity=.5] \p circle[radius=1.30pt];
\foreach \p in {(0.6751,0.9107),(0.9919,0.2017),(1.0329,-0.1789),(-0.3578,1.0895),(-0.3169,0.7090),(0.0409,-0.3805),(0.3578,-1.0895),(-1.0329,0.1789),(-0.9919,-0.2017),(-0.6751,-0.9107)}
  \fill[polyedge] \p circle[radius=1.55pt];
\node[font=\small,anchor=north] at (0,-1.58) {$\lvert\mathrm{GHZ}_4\rangle$};
\end{scope}
\begin{scope}[shift={(11.900,1.92)}]
\path[rear,fill=polyorange] (-0.7782,0.0113) -- (-0.1606,0.1368) -- (0.0621,-0.5415) -- (-0.5554,-0.6670) -- cycle;
\path[rear,fill=polyblue] (0.8723,-0.0420) -- (0.4520,-0.6090) -- (0.0621,-0.5415) -- (-0.1606,0.1368) -- (0.0942,0.4806) -- (0.7372,0.3692) -- cycle;
\path[rear,fill=polyblue] (-0.8978,0.2789) -- (-0.4775,0.8459) -- (-0.1031,0.9220) -- (0.0942,0.4806) -- (-0.1606,0.1368) -- (-0.7782,0.0113) -- cycle;
\path[rear,fill=polyorange] (0.5399,0.8106) -- (0.7372,0.3692) -- (0.0942,0.4806) -- (-0.1031,0.9220) -- cycle;
\path[rear,fill=polyblue] (0.1031,-0.9220) -- (-0.5399,-0.8106) -- (-0.5554,-0.6670) -- (0.0621,-0.5415) -- (0.4520,-0.6090) -- (0.4775,-0.8459) -- cycle;
\path[rear,fill=polyorange] (0.8723,-0.0420) -- (0.8978,-0.2789) -- (0.4775,-0.8459) -- (0.4520,-0.6090) -- cycle;
\path[rear,fill=polyblue] (-0.7782,0.0113) -- (-0.5554,-0.6670) -- (-0.5399,-0.8106) -- (-0.7372,-0.3692) -- (-0.8723,0.0420) -- (-0.8978,0.2789) -- cycle;
\path[front,fill=polyblue] (0.5554,0.6670) -- (0.7782,-0.0113) -- (0.8978,-0.2789) -- (0.8723,-0.0420) -- (0.7372,0.3692) -- (0.5399,0.8106) -- cycle;
\path[front,fill=polyorange] (-0.4775,0.8459) -- (-0.8978,0.2789) -- (-0.8723,0.0420) -- (-0.4520,0.6090) -- cycle;
\path[front,fill=polyblue] (0.5399,0.8106) -- (-0.1031,0.9220) -- (-0.4775,0.8459) -- (-0.4520,0.6090) -- (-0.0621,0.5415) -- (0.5554,0.6670) -- cycle;
\path[front,fill=polyorange] (0.1031,-0.9220) -- (-0.0942,-0.4806) -- (-0.7372,-0.3692) -- (-0.5399,-0.8106) -- cycle;
\path[front,fill=polyblue] (0.7782,-0.0113) -- (0.1606,-0.1368) -- (-0.0942,-0.4806) -- (0.1031,-0.9220) -- (0.4775,-0.8459) -- (0.8978,-0.2789) -- cycle;
\path[front,fill=polyblue] (-0.7372,-0.3692) -- (-0.0942,-0.4806) -- (0.1606,-0.1368) -- (-0.0621,0.5415) -- (-0.4520,0.6090) -- (-0.8723,0.0420) -- cycle;
\path[front,fill=polyorange] (0.7782,-0.0113) -- (0.5554,0.6670) -- (-0.0621,0.5415) -- (0.1606,-0.1368) -- cycle;
\foreach \p in {(0.0942,0.4806),(0.4520,-0.6090),(-0.1606,0.1368),(0.0621,-0.5415),(-0.7782,0.0113),(-0.5554,-0.6670)}
  \fill[polyedge,opacity=.5] \p circle[radius=1.30pt];
\foreach \p in {(0.5399,0.8106),(0.7372,0.3692),(0.5554,0.6670),(0.8723,-0.0420),(0.7782,-0.0113),(0.8978,-0.2789),(-0.1031,0.9220),(-0.0621,0.5415),(0.1606,-0.1368),(0.4775,-0.8459),(-0.4775,0.8459),(-0.4520,0.6090),(-0.0942,-0.4806),(0.1031,-0.9220),(-0.8978,0.2789),(-0.8723,0.0420),(-0.7372,-0.3692),(-0.5399,-0.8106)}
  \fill[polyedge] \p circle[radius=1.55pt];
\node[font=\small,anchor=north] at (0,-1.58) {$\lvert\mathrm{W}_4\rangle$};
\end{scope}
\begin{scope}[shift={(15.300,1.92)}]
\path[sheet,fill=polyorange] (1.3497,-0.8879) -- (0.7160,0.5302) -- (-1.3497,0.8879) -- (-0.7160,-0.5302) -- cycle;
\foreach \p in {(1.3497,-0.8879),(0.7160,0.5302),(-1.3497,0.8879),(-0.7160,-0.5302)}
  \fill[polyedge] \p circle[radius=1.70pt];
\node[font=\small,anchor=north] at (0,-1.58) {$\lvert\Phi^+\rangle_{12}\otimes\lvert\Phi^+\rangle_{34}$};
\end{scope}
\end{tikzpicture}%
}
\caption{Four-qubit entropy base polytopes drawn in a common orthographic projection and at the same scale, ordered by decreasing $\mathcal{G}_4^3$ from left to right. Blue and orange faces correspond to $i|jkl$ and $ij|kl$ cut planes, respectively. Dots mark vertices, and translucent faces reveal rear edges. Each cut can contribute two opposite faces at $x(I)=\pm\mathcal{E}_\psi(I)$. For the product of two Bell pairs, the planes for the $12|34$ cut coincide at $x_1+x_2=0$.}
\label{fig:4-polytopes}
\end{figure*}

\paragraph*{Quadripartite.}
Let $|\psi\rangle$ be a pure quadripartite state with arbitrary finite local dimensions. Its seven distinct bipartitions comprise four singleton cuts $i|jkl$ and three balanced cuts $ij|kl$ for distinct $i,j,k,l\in[4]$. Let $\mathcal{B}\coloneqq\bigl\{\{1,2\},\{1,3\},\{1,4\}\bigr\}$ contain one side of each balanced cut. With $s_i$ and $T$ as above, write $t_I\coloneqq\mathcal{E}_\psi(I)$ for $I\in\mathcal{B}$, with $t_{ij}$ denoting $t_{\{i,j\}}$. Set $\eta_I\coloneqq T/2-t_I$ and $\delta_I\coloneqq\sum_{i\in I}s_i-\sum_{i\in\bar{I}}s_i$. The three-dimensional volume is
\begin{equation}\label{four-volume}
\mathcal{G}_4(\psi)^3
=\frac{1}{3}\Bigl(T^3-\sum_{i\in[4]}(T-2s_i)^3 +\sum_{I\in\mathcal{B}}\bigl(3\eta_I\delta_I^2 -4\eta_I^3\bigr)\Bigr).
\end{equation}
The singleton inequalities define $\mathcal{Q}_\psi$, and each balanced cut can remove two opposite caps from it. The weak-monotonicity bounds underlying the quadripartite two-marginal triangle inequality of Ref.~\cite{Gharahi26} make the interiors of caps from distinct cuts disjoint. The marginal bound~\eqref{SMEI} and the Araki--Lieb inequality \cite{AL70} determine the range and cross sections of each cap. Appendix~\ref{app:explicit_volumes} derives Eqs.~\eqref{bipartite-measure}--\eqref{four-volume}. More generally, $\mathcal{P}(f)$ is a generalized permutohedron, whose volume is a homogeneous polynomial in its defining parameters on the whole deformation cone~\cite[Proposition~6.2]{Postnikov09}. Hence $\mathcal{G}_n(\psi)^{n-1}$ is a single homogeneous polynomial of degree $n-1$ in the cut entropies, valid for all pure states; Eqs.~\eqref{bipartite-measure}--\eqref{four-volume} are the cases $n=2,3,4$.

\begin{table}[t]
\caption{Four-qubit states of Fig.~\ref{fig:4-polytopes} in decreasing order of $\mathcal{G}_4^3=\Vol_3(\mathcal{P}_\psi)$. Cut entropies are in bits and volumes in bits cubed. In every row the four singleton entropies coincide, $s_i=s$, and $t_{12},t_{13},t_{14}$ are the balanced-cut entropies of Eq.~\eqref{four-volume}. Here $t_*=\log_2(2\sqrt{3})\simeq1.792$ and $H_2(1/4)\simeq0.811$. The last column is $\widehat{\mathcal{G}}_4=\mathcal{G}_4/(32/3)^{1/3}$, normalized by the largest volume allowed for four qubits, as discussed below.}
\begin{ruledtabular}
\begin{tabular}{lcccc}
State & $s$ & $(t_{12},t_{13},t_{14})$ & $\mathcal{G}_4^3$ & $\widehat{\mathcal{G}}_4$\\
\hline
$|\mathrm{HS}_4\rangle$ & $1$ & $(t_*,t_*,t_*)$ & $10.631$ & $0.999$\\
$|\mathrm{Cl}_4\rangle$ & $1$ & $(1,2,2)$ & $28/3$ & $0.956$\\
$|\mathrm{GHZ}_4\rangle$ & $1$ & $(1,1,1)$ & $20/3$ & $0.855$\\
$|\mathrm{W}_4\rangle$ & $H_2(1/4)$ & $(1,1,1)$ & $4.730$ & $0.763$\\
$|\Phi^+\rangle_{12}\otimes|\Phi^+\rangle_{34}$ & $1$ & $(0,2,2)$ & $0$ & $0$\\
\end{tabular}
\end{ruledtabular}
\label{tab:four}
\end{table}

\paragraph*{Four-qubit examples.}
Figure~\ref{fig:4-polytopes} and Table~\ref{tab:four} show five four-qubit examples. The Higuchi--Sudbery state \cite{HS00} is
\begin{equation*}
\begin{aligned}
|\mathrm{HS}_4\rangle=\tfrac{1}{\sqrt6}\bigl(&
|0011\rangle+|1100\rangle+\omega(|0101\rangle+|1010\rangle) \\
&+\omega^2(|0110\rangle+|1001\rangle)\bigr),
\end{aligned}
\end{equation*}
where $\omega\coloneqq{\rm e}^{2\pi\ii/3}$. Its singleton entropies are one bit and its three balanced entropies are $1+\tfrac{1}{2}\log_2 3\eqqcolon t_*$. The linear cluster state \cite{BR01}, GHZ state, and W state in Fig.~\ref{fig:4-polytopes} are
\begin{equation*}
\begin{aligned}
&|\mathrm{Cl}_4\rangle=\tfrac1{\sqrt2}\bigl(|00\rangle_{12}|\Phi^+\rangle_{34}+|11\rangle_{12}|\Phi^-\rangle_{34}\bigr),\\
&|\mathrm{GHZ}_4\rangle=\tfrac1{\sqrt2}\bigl(|0000\rangle+|1111\rangle\bigr),\\
&|\mathrm{W}_4\rangle=\tfrac12\bigl(|0001\rangle+|0010\rangle+|0100\rangle+|1000\rangle\bigr),
\end{aligned}
\end{equation*}
where $|\Phi^{\pm}\rangle=(|00\rangle\pm|11\rangle)/\sqrt2$. The last state is two Bell pairs $|\Phi^+\rangle_{12}\otimes|\Phi^+\rangle_{34}$. Table~\ref{tab:four} gives the cut entropies and volumes, with binary entropy $H_2(p)=-p\log_2p-(1-p)\log_2(1-p)$ \cite{Shannon48}. The GHZ and cluster states both have a minimum cut entropy of one bit, and the balanced cuts give them different volumes.

\paragraph*{Independent blocks.}
If $|\psi\rangle$ factors into $r$ indecomposable pure states on disjoint groups of parties, then $\dim\mathcal{P}_\psi=n-r$ (Appendix~\ref{app:products}). Thus full dimension detects GME and dimension loss counts independent blocks. For two Bell pairs, the polytope is a square of side $2\sqrt2$ in $x_1+x_2=0$. The states $|0\rangle_1\otimes|\mathrm{GHZ}_3\rangle_{234}$, $|00\rangle_{12}\otimes|\Phi^+\rangle_{34}$, and $|0000\rangle$ give, respectively, a hexagon, a segment, and the origin; all have $\mathcal{G}_4=0$. The hexagon lies in the plane $x_1=0$ and has area $3\sqrt3$, while the segment has length $2\sqrt2$.

\paragraph*{Entanglement networks.}
Bipartite entanglement networks give a computable family for every $n$. Let $\Gamma$ be a graph on the parties with an independent pure bipartite state on each edge $e=\{i,j\}$, each party holding all systems on its incident edges, and let $w_e\geq0$ be the entanglement entropy of the edge state. Every cut entropy of the global state $|\psi_\Gamma\rangle$ is the sum of $w_e$ over the edges crossing the cut. By Eq.~\eqref{minkowski-sum}, $\mathcal{P}_{\psi_\Gamma}$ is therefore the Minkowski sum of the segments $\{\xi(\mathbf{e}_i-\mathbf{e}_j):|\xi|\leq w_e\}$, where $\mathbf{e}_i$ is the $i$th standard coordinate vector. Its volume is
\begin{equation}\label{network-volume}
\mathcal{G}_n(\psi_\Gamma)^{n-1}=2^{n-1}\sqrt n\sum_{\tau}\prod_{e\in\tau}w_e=2^{n-1}\sqrt n\det L_\Gamma^{(r)},
\end{equation}
where $\tau$ ranges over the spanning trees of $\Gamma$ and $L_\Gamma^{(r)}$ is the weighted graph Laplacian with one row and the corresponding column deleted. The first equality is proved in Appendix~\ref{app:products}, and the second is the weighted matrix-tree theorem \cite{DP14}. Positive volume is therefore equivalent to connectivity of the links that carry entanglement.

The volume is sensitive to which bipartitions carry which entropies. Consider two four-party networks of independent Bell pairs, both with local dimensions $(d_1,d_2,d_3,d_4)=(16,16,4,4)$. The first has two Bell pairs on each of the links $12$, $13$, and $24$. The second has three on $12$ and one on each of $13$, $24$, and $34$. Both states have singleton entropies $(4,4,2,2)$. Their balanced-cut triples $(t_{12},t_{13},t_{14})$ are $(4,2,6)$ and $(2,4,6)$, respectively. A cut crossing $k$ Bell pairs has entropy $k$ and concurrence $\sqrt{2(1-2^{-k})}$. Thus the two states have equal minimum-concurrence, geometric-mean, and concurrence-pyramid values \cite{MCCSGH11,LS22,ZMFW24}. Their polytopes differ: the first network is a tree with edge weights $2,2,2$, and the second is a four-cycle with weights $3,1,1,1$, so their spanning-tree sums are $8$ and $3+3+3+1=10$. Equation~\eqref{network-volume}, or equivalently Eq.~\eqref{four-volume}, gives $\mathcal{G}_4^3=128$ and $160$, respectively.

\section{Normalization and maximizers}

Fix local dimensions $d_i\geq2$ and write $D_I\coloneqq\prod_{i\in I}d_i$ for the Hilbert-space dimension of subsystem $I$. The singleton bounds $\mathcal{E}_\psi(\{i\})\leq\log_2 d_i$ and Eq.~\eqref{SMEI} give $\mathcal{E}_\psi(I)\leq\min\bigl(\log_2 D_I,\log_2 D_{\bar{I}}\bigr)$. The reference polytope is the box section~\eqref{box-section-set} with half-widths $\log_2 d_i$,
\begin{equation}\label{reference-polytope}
\mathcal{P}_{\mathrm{ref}}
\coloneqq\bigl\{x\in\mathcal{L}_n: |x_i|\leq\log_2 d_i~~\forall\ i\bigr\}.
\end{equation}
The singleton bounds give $\mathcal{P}_\psi\subseteq\mathcal{P}_{\mathrm{ref}}$. Since the reference polytope has positive volume, we define
\begin{equation}\label{normalized-measure}
\widehat{\mathcal{G}}_n(\psi)
\coloneqq\frac{\mathcal{G}_n(\psi)}
{\bigl(\Vol_{n-1}(\mathcal{P}_{\mathrm{ref}})\bigr)^{1/(n-1)}}.
\end{equation}
Thus $0\leq\widehat{\mathcal{G}}_n(\psi)\leq1$. Appendix~\ref{app:geometric-truncation} gives the denominator in closed form. For fixed local spaces, the same rescaling applies to the convex roof and preserves monotonicity on average under LOCC.

The maximum of $x(I)$ on $\mathcal{P}_{\mathrm{ref}}$ is $\min\bigl(\log_2 D_I,\log_2 D_{\bar{I}}\bigr)$, and any cut whose entropy falls below this value removes positive volume from $\mathcal{P}_{\mathrm{ref}}$ (Appendix~\ref{app:geometric-truncation}). Conversely, if all cut entropies attain their upper bounds, then $\mathcal{P}_\psi=\mathcal{P}_{\mathrm{ref}}$. Hence $\widehat{\mathcal{G}}_n(\psi)=1$ precisely when, across every bipartition, the reduced state on a side of smaller Hilbert-space dimension is maximally mixed. For a common local dimension, this is the defining condition for absolutely maximally entangled (AME) states \cite{RBRLZ26}. For example, $|\mathrm{GHZ}_3\rangle$ is AME and its hexagon equals $\mathcal{P}_{\mathrm{ref}}$, so $\widehat{\mathcal{G}}_3(\mathrm{GHZ}_3)=1$.

No four-qubit AME state exists \cite{HS00}, so the sharp four-qubit maximum lies below the reference value. Reference~\cite[Theorem~1]{Lewis26} proved the Higuchi--Sudbery conjecture: the mean entropy of the three balanced cuts of a four-qubit pure state is at most $t_*$, with equality exactly on the local-unitary orbits of $|\mathrm{HS}_4\rangle$ and its complex conjugate. Combining this external bound with Eq.~\eqref{minkowski-sum} and the Brunn--Minkowski inequality gives
\begin{equation}\label{four-qubit-maximum}
\mathcal{G}_4(\psi)\leq\bigl(\tfrac{32}{3}-4(2-t_*)^3\bigr)^{1/3},
\end{equation}
with equality precisely for $|\mathrm{HS}_4\rangle$ and its complex conjugate up to local unitaries (Appendix~\ref{app:explicit_volumes}). The conjugate ket is obtained by replacing $\omega$ by $\bar{\omega}$ above. The two orbits are exchanged by a transposition of two qubits \cite[Remark~5]{Lewis26}, so the maximizer is unique up to local unitaries and party relabeling. The right-hand side is Eq.~\eqref{four-volume} evaluated at $s_i=1$ and $t_I=t_*$, so the normalized four-qubit maximum is $\widehat{\mathcal{G}}_4(\mathrm{HS}_4)\approx 0.9989$ (Table~\ref{tab:four}).

To locate typical states on this scale, Appendix~\ref{app:random} evaluates $\widehat{\mathcal{G}}_3$ and $\widehat{\mathcal{G}}_4$ on $10\,000$ Haar-random states of three and four qubits. The sample means are $0.719$ and $0.847$, respectively.

\section{Conclusion}

The entropy base polytope retains every bipartition entropy as a support value. Minkowski linearity and the Brunn--Minkowski inequality yield average LOCC monotonicity of its volume root, defining a faithful GME measure for arbitrary party numbers and finite local dimensions. The measure extends to mixed states through the convex roof and is superadditive under tensor products grouped by party; for two GME pure states, equality holds precisely when their cut-entropy profiles are proportional. Up to universal factors, it reduces to the entanglement entropy for two parties and the Heron area of a triangle with side lengths given by the square roots of the singleton entropies for three. For four parties, its cube is an explicit cubic polynomial in the seven cut entropies. For networks of bipartite entanglement, the polytope volume is proportional to a weighted spanning-tree sum. The resulting measure distinguishes states that the minimum-concurrence, geometric-mean concurrence, and concurrence-pyramid measures cannot. For equal local dimensions, the normalized measure equals one precisely on absolutely maximally entangled states. For four qubits, the Higuchi--Sudbery state uniquely maximizes the measure up to local unitaries and party relabeling. Appendices~\ref{app:locc-example} and~\ref{app:random} illustrate local filtering and the distribution of the measure on Haar-random qubit states.

Several questions remain open. The vertex construction is exact but uses $n!$ orderings, so efficient volume estimation~\cite{DFK91} for many parties is needed. Computable bounds on the convex roof would make the measure applicable to noisy experimental states. The maximizers of the normalized measure are known when absolutely maximally entangled states exist and for four qubits, but not for other party numbers and local dimensions. Finally, the monotonicity argument applies to any family of cut functions that decreases on average under LOCC and vanishes exactly on product cuts (Appendix~\ref{app:convex-roof}), whereas cut support and Minkowski additivity additionally require submodularity; identifying other physically motivated functions with both properties would extend the construction beyond the von Neumann entropy.

\paragraph*{Acknowledgments.} The author acknowledges financial support from the European Union under ``ERC Advanced Grant TAtypic, Project No.~101142236''. The views and opinions expressed are, however, those of the author only and do not necessarily reflect those of the European Union or the European Research Council Executive Agency. Neither the European Union nor the granting authority can be held responsible for them.

\paragraph*{AI disclosure.}
The author developed the research, performed the analysis, and prepared the manuscript. GPT-6.1 Sol (OpenAI) assisted with drafting and editing, checking mathematical arguments, bibliographic research, preparing polytope figures, and developing Python code for the qubit examples and numerical plots in Appendices~\ref{app:locc-example} and~\ref{app:random}. The author independently verified the literature comparison, reviewed the figures, and takes full responsibility for the manuscript and code.

\paragraph*{Data and code availability.}
The Python code~\cite{GharahiCode26} reproduces all numerical results, tables, and data figures and is also provided as an ancillary file with the arXiv version.
\appendix
\setcounter{secnumdepth}{2}
\section{Geometry of the marginal constraints}\label{app:geometric-truncation}

Fix half-widths $s_1,\ldots,s_n\geq0$, let $\mathcal{Q}(s)$ be the box section of Eq.~\eqref{box-section-set}, and define $T\coloneqq\sum_i s_i$ and $a_+\coloneqq\max(a,0)$. The volume of the box section is
\begin{equation}\label{box-section}
\Vol_{n-1}(\mathcal{Q}(s))
=\frac{\sqrt n}{(n-1)!}\!
\sum_{J\subseteq[n]}(-1)^{|J|}
\Bigl(T-2\sum_{j\in J}s_j\Bigr)_+^{n-1}.
\end{equation}
To derive it, translate by $(s_1,\ldots,s_n)$ and compute the volume of the region $0\leq y_i\leq2s_i$, $\sum_i y_i\leq r$ by inclusion--exclusion over the upper bounds. The result is a signed sum of simplex volumes $\bigl(r-2\sum_{j\in J}s_j\bigr)_+^n/n!$. Differentiate at $r=T$ and multiply by $\sqrt n$, the norm of the normal to the slice. Degenerate boxes follow by continuity. With $s_i=\log_2 d_i$, Eq.~\eqref{box-section} gives the volume of the reference polytope~\eqref{reference-polytope}, and with $s_i=\mathcal{E}_\psi(\{i\})$ it gives the volume of $\mathcal{Q}_\psi$.

For a nontrivial subset $I$, put
\begin{equation}\label{singleton-bound}
w(I)\coloneqq\min\Bigl\{\sum_{i\in I}s_i,\,\sum_{i\in\bar{I}}s_i\Bigr\}.
\end{equation}
This quantity is the largest value of $|x(I)|$ on the box section,
\begin{equation}\label{box-cut-maximum}
\max_{x\in\mathcal{Q}(s)}|x(I)|=w(I).
\end{equation}
Indeed, every $x\in\mathcal{Q}(s)$ satisfies $|x(I)|\leq\sum_{i\in I}|x_i|\leq\sum_{i\in I}s_i$. Since $x(I)=-x(\bar{I})$ on $\mathcal{L}_n$, the analogous bound holds for the complement, which gives the upper bound. To show that it is attained, let $A\coloneqq\sum_{i\in I}s_i$ and $B\coloneqq\sum_{i\in\bar{I}}s_i$, and assume without loss of generality that $A\leq B$. For $B>0$, the point $x^\star$ with $x^\star_i=s_i$ for $i\in I$ and $x^\star_j=-(A/B)s_j$ for $j\in\bar{I}$ belongs to $\mathcal{Q}(s)$ and satisfies $x^\star(I)=A=w(I)$. The case $B=0$ is immediate.

If all $s_i>0$ and $0\leq e<w(I)$, imposing $|x(I)|\leq e$ removes a set of positive $(n-1)$-dimensional volume from $\mathcal{Q}(s)$. For $\lambda\in\bigl(e/w(I),1\bigr)$, the point $\lambda x^\star$ satisfies $|\lambda x^\star_i|<s_i$ for every $i$, so it is an interior point of $\mathcal{Q}(s)$ in $\mathcal{L}_n$, and $\lambda x^\star(I)>e$. A neighborhood of $\lambda x^\star$ in $\mathcal{L}_n$ therefore lies in $\mathcal{Q}(s)$ and violates the new bound. By central symmetry, the same holds near $-\lambda x^\star$.

For a pure state, take $s_i=\mathcal{E}_\psi(\{i\})$, so that $\mathcal{Q}(s)=\mathcal{Q}_\psi$ and $w(I)$ becomes the right-hand side of Eq.~\eqref{SMEI}, which we denote by $w_\psi(I)$. Equation~\eqref{SMEI} then states $\mathcal{E}_\psi(I)\leq w_\psi(I)$, and we define the nonnegative truncation deficit
\begin{equation}\label{truncation-deficit}
\Delta_\psi(I)\coloneqq w_\psi(I)-\mathcal{E}_\psi(I)\geq0.
\end{equation}
If $\Delta_\psi(I)=0$, the constraint $|x(I)|\leq\mathcal{E}_\psi(I)$ is redundant with respect to $\mathcal{Q}_\psi$. If $\Delta_\psi(I)>0$ and $\mathcal{Q}_\psi$ is full-dimensional, the constraint removes two opposite portions of $\mathcal{Q}_\psi$ of positive volume. Such a constraint may, however, become redundant once other cut constraints have been imposed.

The deficit has a direct information-theoretic interpretation. Define the total correlation within a subsystem $I$ by
\begin{equation}\label{total-correlation}
C_\psi(I)\coloneqq
\sum_{i\in I}\mathcal{S}(\varrho_i)-\mathcal{S}(\varrho_I).
\end{equation}
Using $\mathcal{E}_\psi(I)=\mathcal{E}_\psi(\bar{I})$, we obtain
\begin{equation}\label{deficit-correlation}
\Delta_\psi(I)=\min\bigl\{C_\psi(I),C_\psi(\bar{I})\bigr\}.
\end{equation}
Thus the truncation deficit of a bipartition is the smaller of the total correlations within its two complementary subsystems.

To translate this deficit into a Euclidean distance within $\mathcal{L}_n$, let $\mathbf{1}$ denote the all-ones vector. Since $x(I)=\langle\mathbf{1}_I,x\rangle$, the normal vector of the corresponding cutting hyperplane within $\mathcal{L}_n$ is the orthogonal projection $\mathbf{u}_I\coloneqq\mathbf{1}_I-(|I|/n)\mathbf{1}$, whose Euclidean norm satisfies $\|\mathbf{u}_I\|_2^2=|I|(n-|I|)/n$. Consequently, the perpendicular distance within $\mathcal{L}_n$ between the parallel hyperplanes $x(I)=w_\psi(I)$ and $x(I)=\mathcal{E}_\psi(I)$ is
\begin{equation}\label{truncation-depth}
\mathsf{d}_\psi(I)=\frac{\Delta_\psi(I)}{\|\mathbf{u}_I\|_2}
=\sqrt{\frac{n}{|I|(n-|I|)}}\,\min\bigl\{C_\psi(I),C_\psi(\bar{I})\bigr\}.
\end{equation}
The same distance separates the corresponding pair of hyperplanes on the opposite side of the origin. The deficit $\Delta_\psi(I)$ is measured in bits along the cut functional $x(I)$, whereas $\mathsf{d}_\psi(I)$ is the Euclidean depth of the cap; the geometric factor in Eq.~\eqref{truncation-depth} converts one into the other.

The support function of Eq.~\eqref{cut-support} puts both distances on a common footing. Since $\mathbf{u}_I-\mathbf{1}_I$ is proportional to $\mathbf{1}$, which is orthogonal to $\mathcal{L}_n$, Eqs.~\eqref{cut-support} and \eqref{box-cut-maximum} give $h_{\mathcal{P}_\psi}(\mathbf{u}_I)=\mathcal{E}_\psi(I)$ and $h_{\mathcal{Q}_\psi}(\mathbf{u}_I)=w_\psi(I)$. Because $\mathbf{u}_I\in\mathcal{L}_n$, the supporting hyperplane $x(I)=\mathcal{E}_\psi(I)$ of $\mathcal{P}_\psi$ lies at distance
\begin{equation}\label{support-distance}
\frac{h_{\mathcal{P}_\psi}(\mathbf{u}_I)}{\|\mathbf{u}_I\|_2}=\sqrt{\frac{n}{|I|(n-|I|)}}\,\mathcal{E}_\psi(I)
\end{equation}
from the origin, and by central symmetry the width of $\mathcal{P}_\psi$ in the direction $\mathbf{u}_I$ is twice this value. Each cut entropy thus fixes the half-width of $\mathcal{P}_\psi$ normal to its cut planes, up to a factor depending only on $|I|$, and the truncation depth~\eqref{truncation-depth} is the difference between the corresponding half-widths of $\mathcal{Q}_\psi$ and $\mathcal{P}_\psi$.

For bipartite and tripartite pure states, every nontrivial bipartition has a singleton on at least one side. Since $C_\psi(\{i\})=0$, Eq.~\eqref{deficit-correlation} gives $\Delta_\psi(I)=0$ for every nontrivial $I$, and hence $\mathcal{P}_\psi=\mathcal{Q}_\psi$ for $n=2,3$. From $n=4$ on, bipartitions with at least two parties on each side can have nonzero deficits, so higher-order marginal entropies modify the geometry beyond that determined by the singleton entropies.

The same argument gives the saturation criterion for the normalized measure~\eqref{normalized-measure}. With $s_i=\log_2 d_i$, the box section $\mathcal{Q}(s)$ is $\mathcal{P}_{\mathrm{ref}}$, all half-widths are positive, and $w(I)=\min\bigl(\log_2 D_I,\log_2 D_{\bar{I}}\bigr)$. If some cut has $\mathcal{E}_\psi(I)<w(I)$, then $\mathcal{P}_\psi\subseteq\mathcal{P}_{\mathrm{ref}}$ misses a set of positive volume and $\widehat{\mathcal{G}}_n(\psi)<1$. If every cut, singletons included, attains $w(I)$, then Eq.~\eqref{box-cut-maximum} makes every constraint in Eq.~\eqref{polytope} redundant on $\mathcal{P}_{\mathrm{ref}}$, so $\mathcal{P}_\psi=\mathcal{P}_{\mathrm{ref}}$.

\section{Submodular structure and volume computation}\label{app:volume}

Let $f$ be a function of the type used in Eqs.~\eqref{cut-support} and \eqref{minkowski-sum}. For a permutation $\pi\in\mathfrak{S}_n$, where $\mathfrak{S}_n$ is the set of permutations of $[n]$, define $I_k^\pi\coloneqq\{\pi(1),\ldots,\pi(k)\}$ and $I_0^\pi\coloneqq\emptyset$. The associated greedy vector $v^\pi\coloneqq(v_1^\pi,\ldots,v_n^\pi)$ has coordinates
\begin{equation}\label{greedy-vertices}
v^\pi_{\pi(k)}\coloneqq f(I_k^\pi)-f(I_{k-1}^\pi).
\end{equation}
The increments telescope to zero over all parties. For $\pi(k)\in I$, submodularity bounds the increment at $I_{k-1}^\pi$ by the increment at the smaller set $I\cap I_{k-1}^\pi$. Summing over the parties in $I$ gives $v^\pi(I)\leq f(I)$. Applying the same bound to $\bar{I}$ gives $v^\pi(I)\geq-f(I)$, so $v^\pi\in\mathcal{P}(f)$ \cite{Bach13}. The increments on every prefix telescope to $v^\pi(I_k^\pi)=f(I_k^\pi)$. Choosing an ordering that lists all parties in $I$ first therefore attains the bound $x(I)\leq f(I)$, which proves Eq.~\eqref{cut-support}.

We now evaluate the support function $h_{\mathcal{P}(f)}$ of Eq.~\eqref{cut-support} in a general direction $z\in\mathbbm{R}^n$. Order the parties so that $z_{\pi(1)}\geq\cdots\geq z_{\pi(n)}$. Substituting $x_{\pi(k)}=x(I_k^\pi)-x(I_{k-1}^\pi)$ into the inner product gives
\begin{equation}\label{prefix-sum}
\langle z,x\rangle=\sum_{k=1}^{n-1}\bigl(z_{\pi(k)}-z_{\pi(k+1)}\bigr)x(I_k^\pi),
\end{equation}
where the last prefix has sum $x([n])=0$. The coefficients are nonnegative, and $v^\pi$ attains all the prefix bounds at once. Hence
\begin{equation}\label{support-function}
h_{\mathcal{P}(f)}(z)
=\sum_{k=1}^{n-1}\bigl(z_{\pi(k)}-z_{\pi(k+1)}\bigr)f(I_k^\pi).
\end{equation}
Every direction attains its maximum at a greedy vector. Since a compact convex set is determined by its support function, $\mathcal{P}(f)=\operatorname{conv}\{v^\pi:\pi\in\mathfrak{S}_n\}$. If the components of $z$ are strictly decreasing in the order $\pi$, equality requires every prefix bound to be saturated, which uniquely determines $v^\pi$. The distinct greedy vectors are therefore precisely the vertices of $\mathcal{P}(f)$. Swapping positions $k$ and $k+1$ of $\pi$ changes the greedy vector by $c\,(\mathbf{e}_{\pi(k)}-\mathbf{e}_{\pi(k+1)})$ with $c=f(I_k^\pi)+f(I_{k-1}^\pi\cup\{\pi(k+1)\})-f(I_{k-1}^\pi)-f(I_{k+1}^\pi)\geq0$ by submodularity, so $\mathcal{P}(f)$ is a deformation of the permutohedron, that is, a generalized permutohedron~\cite{Postnikov09}. The right-hand side of Eq.~\eqref{support-function} is linear in $f$. Maximizing $\langle z,ax+by\rangle$ over $x\in\mathcal{P}(f)$ and $y\in\mathcal{P}(g)$ separates into two independent maxima for $a,b\geq0$, so the support functions of both sides of Eq.~\eqref{minkowski-sum} coincide, which proves that identity.

For an $(n-1)$-simplex with vertices $v_0,\ldots,v_{n-1}$ in $\mathcal{L}_n$, let $w_i\coloneqq v_i-v_0$ for $1\leq i\leq n-1$, and let $G$ be the Gram matrix with entries $G_{ij}\coloneqq\langle w_i,w_j\rangle$. Its volume is
\begin{equation}\label{simplex-volume}
\Vol_{n-1}
\bigl(\operatorname{conv}\{v_0,\ldots,v_{n-1}\}\bigr)
=\frac{1}{(n-1)!}\sqrt{\det G}.
\end{equation}
The square root of the Gram determinant gives the volume of the parallelepiped spanned by the edge vectors. Dividing by $(n-1)!$ gives the simplex volume. This formula uses the original coordinates in $\mathbbm{R}^n$ and automatically gives the volume in the metric of $\mathcal{L}_n$.

The construction gives a finite procedure for computing $\mathcal{G}_n(\psi)$. Starting from the computational-basis coefficients of $|\psi\rangle$, verify normalization and compute $\varrho_I$ for one representative of each unordered nontrivial bipartition. If $\lambda_j$ are its nonzero eigenvalues, evaluate $\mathcal{E}_\psi(I)=-\sum_j\lambda_j\log_2\lambda_j$ and use purity for the complementary cut, with $\mathcal{E}_\psi(\emptyset)=\mathcal{E}_\psi([n])=0$. Form all greedy vertices using Eq.~\eqref{greedy-vertices} with $f=\mathcal{E}_\psi$, remove duplicates, and take their convex hull. If its dimension is below $n-1$, its $(n-1)$-dimensional volume is zero. Otherwise, triangulate each facet into $(n-2)$-simplices and join each to the origin, which is interior in $\mathcal{L}_n$ because the full-dimensional polytope is symmetric about the origin. Sum the simplex volumes using Eq.~\eqref{simplex-volume} and take the $(n-1)$-th root, or exploit symmetry to evaluate the volume directly. For GME states of three and four parties, the polytopes have dimensions two and three, respectively, while their coordinates lie in $\mathbbm{R}^3$ and $\mathbbm{R}^4$.

In the algorithm below, $\mathcal{V}$ is the set of distinct greedy vertices, $\mathcal{T}$ is a triangulation of the boundary, and $V$ is the accumulated volume. Each $\sigma\in\mathcal{T}$ has $n-1$ vertices $w_1,\ldots,w_{n-1}$. These are also the edge vectors of the simplex obtained by adjoining the origin, so $G_\sigma\coloneqq(\langle w_i,w_j\rangle)_{i,j=1}^{n-1}$ is its Gram matrix. All coordinates remain in $\mathbbm{R}^n$.

\medskip
\noindent\fbox{\begin{minipage}{\dimexpr\columnwidth-2\fboxsep-2\fboxrule\relax}
\small\raggedright
\noindent\textbf{Algorithm (computing the polytope measure).}\par\smallskip
\noindent\textbf{Input:} normalized pure $|\psi\rangle$, $n\geq2$.
\begin{tabbing}
\quad\=\quad\=\quad\=\kill
\>$\mathcal{E}_\psi(\emptyset)\gets0$; $\mathcal{E}_\psi([n])\gets0$\\
\>\textbf{For each} unordered nontrivial cut $I\,|\,\bar I$:\\
\>\>$\varrho_I\gets\Tr_{\bar I}|\psi\rangle\langle\psi|$\\
\>\>Compute its nonzero eigenvalues $\lambda_j$.\\
\>\>$\mathcal{E}_\psi(I)\gets-\sum_j\lambda_j\log_2\lambda_j$\\
\>\>$\mathcal{E}_\psi(\bar I)\gets\mathcal{E}_\psi(I)$\\[2pt]
\>$\mathcal{V}\gets\emptyset$\\
\>\textbf{For each} $\pi\in\mathfrak{S}_n$:\\
\>\>\textbf{For} $k=1,\ldots,n$:\\
\>\>\>$v^\pi_{\pi(k)}\gets\mathcal{E}_\psi(I_k^\pi)-\mathcal{E}_\psi(I_{k-1}^\pi)$\\
\>\>$\mathcal{V}\gets\mathcal{V}\cup\{v^\pi\}$\\[2pt]
\>\textbf{If} $\dim\operatorname{span}\mathcal{V}<n-1$: \textbf{return} $0$.\\
\>Form $\mathcal{P}_\psi=\operatorname{conv}\mathcal{V}$.\\
\>Triangulate its boundary into $\mathcal{T}$; $V\gets0$.\\
\>\textbf{For each} $\sigma\in\mathcal{T}$:\\
\>\>$V\gets V+\sqrt{\det G_\sigma}/(n-1)!$\\
\>\textbf{Return} $\mathcal{G}_n(\psi)=V^{1/(n-1)}$.
\end{tabbing}
\end{minipage}}
\medskip

Here $\gets$ denotes assignment. Set insertion removes duplicates, and each boundary simplex is counted once. The algorithm uses exact arithmetic; numerical implementations specify tolerances for zero eigenvalues, duplicate vertices, and rank. An orthonormal basis of $\mathcal{L}_n$ may be used internally by a convex-hull routine, but is unnecessary for the Gram formula. The exhaustive vertex construction uses $n!$ orderings.

For $|\mathrm{GHZ}_3\rangle$, tracing out qubits $2,3$ gives $\varrho_1=(|0\rangle\langle0|+|1\rangle\langle1|)/2=\mathbbm{1}_2/2$, since $\langle00|11\rangle=0$. Permutation symmetry and purity therefore give one bit for every nontrivial cut. The entropy increments along any ordering are $1,0,-1$, so the six vertices are the permutations of $(1,0,-1)$. Coning the edges of the hexagon to the origin gives six triangles. For example, take $v_0\coloneqq(0,0,0)$ and the adjacent vertices $v_1\coloneqq(1,-1,0)$ and $v_2\coloneqq(1,0,-1)$. The edge vectors satisfy $\langle w_1,w_1\rangle=\langle w_2,w_2\rangle=2$ and $\langle w_1,w_2\rangle=1$, so the Gram determinant is $2\cdot2-1^2=3$. Each triangle has area $\sqrt3/2$, and the six areas sum to $3\sqrt3$, giving $\mathcal{G}_3(\mathrm{GHZ}_3)=3^{3/4}$.

More generally, every nontrivial cut of the $n$-qubit GHZ state $|\mathrm{GHZ}_n\rangle=(|0\rangle^{\otimes n}+|1\rangle^{\otimes n})/\sqrt2$ has entropy one bit. On $\mathcal{L}_n$, $\max_{\emptyset\neq I\subsetneq[n]}x(I)=\tfrac12\sum_i|x_i|$, so $\mathcal{P}_{\mathrm{GHZ}_n}=\{x\in\mathcal{L}_n:\sum_i|x_i|\leq2\}$ and
\begin{equation}\label{ghz-volume}
\mathcal{G}_n(\mathrm{GHZ}_n)^{n-1}=
\frac{\sqrt n}{(n-1)!}\binom{2n-2}{n-1}.
\end{equation}
To derive Eq.~\eqref{ghz-volume}, consider an orthant with $k$ positive and $n-k$ negative coordinates, $1\leq k\leq n-1$. The positive and negative magnitudes both sum to a common $t$ with $0\leq t\leq1$. The volume in that orthant is
\begin{equation}\label{ghz-orthant}
\sqrt n\int_0^1
\frac{t^{k-1}}{(k-1)!}\,
\frac{t^{n-k-1}}{(n-k-1)!}\,dt.
\end{equation}
The factors of $t$ are the simplex slice densities for the two signs, and $\sqrt n$ is the coarea factor for $x([n])=0$. Summing over the $\binom nk$ orthants and applying Vandermonde's identity gives Eq.~\eqref{ghz-volume}.

\section{Further LOCC properties}\label{app:convex-roof}

\paragraph*{Equality for a local instrument.}
Consider a single-party instrument with pure conditional outputs that preserves local dimensions, applied to a GME pure state $|\psi\rangle$. Equality in Eq.~\eqref{average-locc} holds exactly when every branch of positive probability differs from the input by a unitary on the measured party. Such branches leave every cut entropy unchanged, which proves sufficiency. Conversely, a strict average loss on any cut makes the inclusion in Eq.~\eqref{locc-inclusion} proper by Eq.~\eqref{cut-support}. Since $\mathcal{P}_\psi$ is full-dimensional, a proper closed convex subset has strictly smaller volume, so the average strictly decreases. Equality therefore requires zero average entropy loss on the measured party's cut. The instrument does not change the average reduced state of the complement, so strict concavity of the von Neumann entropy forces the complement's reduced states to coincide in all branches. Their purifications differ by unitaries on the measured party.

\begin{figure*}[t]
\centering
\includegraphics[width=\textwidth]{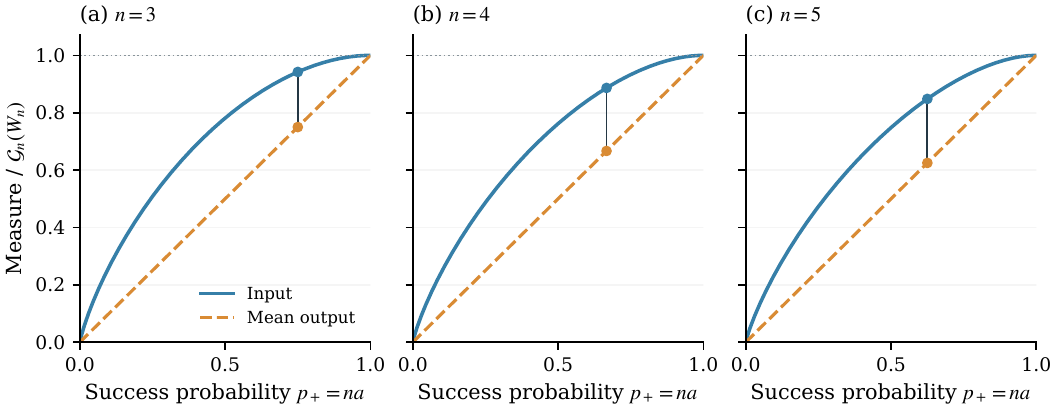}
\caption{LOCC filtering of the family~\eqref{w-family} for $n=3,4,5$. The solid curve is the input measure and the dashed line is the output average, both divided by $\mathcal{G}_n(\mathrm{W}_n)$. The dotted horizontal line gives the conditional successful output. Markers show the examples in Table~\ref{tab:locc-w}; their vertical separation is the average loss in these units. Equality occurs at the product-state limit and at the identity filter.}
\label{fig:locc-w}
\end{figure*}

\paragraph*{Attainment of the convex roof.}
The pure-state function $\psi\mapsto\mathcal{G}_n(\psi)$ is continuous. At fixed local dimensions, the singleton bounds place the polytopes in a common bounded set, and their indicators converge away from the limiting cut hyperplanes as the cut entropies vary. The graph of $\mathcal{G}_n$ on rank-one projectors is therefore compact. If $D$ is the total Hilbert-space dimension, this graph lies in an affine space of dimension $D^2$. Carath\'eodory's theorem \cite[Theorem~17.1]{Rockafellar70} expresses every point of its convex hull using at most $D^2+1$ graph points. Those convex combinations form a compact set, and minimizing the last coordinate at fixed $\varrho$ attains Eq.~\eqref{convex-roof}, as in Proposition~3.5 of Ref.~\cite{Uhlmann10}.

\paragraph*{Volume monotones from other cut functions.}
The proof of Theorem~\ref{thm:gme} uses only two properties of the cut entropies: each cut value is nonincreasing on average under LOCC, and it vanishes exactly on cuts across which the state is a product. Any family of cut functions with these two properties therefore defines a faithful volume monotone through the same slab construction, even without submodularity. As an example distinct from the entropy measure, replace $\mathcal{E}_\psi(I)$ by the squared concurrence $\mathcal{C}_I^2$, where the bipartite concurrence of Ref.~\cite{RBCHM01} on a pure-state cut is
\begin{equation}\label{cut-concurrence}
\mathcal{C}_I=\sqrt{2\bigl(1-\Tr(\varrho_I^2)\bigr)},
\end{equation}
and define
\begin{equation}
\mathcal{P}^{\mathrm{L}}_\psi\coloneqq
\bigl\{x\in\mathcal{L}_n: |x(I)|\leq\mathcal{C}_I^2~~\forall\ \emptyset\neq I\subsetneq[n]\bigr\},
\end{equation}
\begin{equation}
\mathcal{G}^{\mathrm{L}}_n(\psi)\coloneqq\bigl(\Vol_{n-1}(\mathcal{P}^{\mathrm{L}}_\psi)\bigr)^{1/(n-1)}.
\end{equation}
Concavity of the linear entropy makes each $\mathcal{C}_I^2$ nonincreasing on average under LOCC, so steps (ii) and (iii) of the proof of Theorem~\ref{thm:gme} apply verbatim to $\mathcal{G}^{\mathrm{L}}_n$. Because the linear entropy need not be submodular, Eqs.~\eqref{cut-support} and \eqref{minkowski-sum} need not hold for $\mathcal{P}^{\mathrm{L}}_\psi$; the monotonicity argument does not use them. The cut values of this variant are directly accessible: a joint measurement of the commuting local swaps on two copies estimates all the cut purities, since the product of the swap outcomes on $I$ has expectation $\Tr(\varrho_I^2)$ \cite{EAOHHK02}. This procedure does not measure the entropy-based measure $\mathcal{G}_n$, which requires von Neumann entropies.

\section{Local filtering of W states}\label{app:locc-example}

Let $|e_j\rangle\coloneqq|0\rangle^{\otimes(j-1)}\otimes|1\rangle\otimes|0\rangle^{\otimes(n-j)}$ denote the single-excitation basis state associated with party $j$. For $n\geq3$ and $0<a\leq1/n$, define $q\coloneqq1-(n-1)a$ and
\begin{equation}\label{w-family}
|\psi_n(a)\rangle\coloneqq\sqrt a\sum_{j=1}^{n-1}|e_j\rangle+\sqrt q\,|e_n\rangle.
\end{equation}
Since $a,q>0$, both sides of every nontrivial cut carry nonzero excitation weight, so the state is GME. The last party applies the two-outcome filter
\begin{equation}\label{w-filter}
K_{+}\coloneqq\operatorname{diag}(1,\sqrt{a/q}),\quad
K_{-}\coloneqq\sqrt{1-a/q}\,|1\rangle\langle1|.
\end{equation}
The condition $a\leq q$ ensures positivity, and $K_{+}^\dagger K_{+}+K_{-}^\dagger K_{-}=\mathbbm{1}_2$. The $+$ outcome has probability $p_+\coloneqq na$ and gives $|\mathrm{W}_n\rangle\coloneqq n^{-1/2}\sum_{j=1}^n|e_j\rangle$. The $-$ outcome has probability $p_-\coloneqq1-na$ and, when nonzero, gives the fully product state $|e_n\rangle$. Communicating the outcome makes this a one-round LOCC protocol.

For a cut represented by $I\subseteq[n-1]$ with $k\coloneqq|I|\geq1$, the nonzero reduced eigenvalues are $ka$ and $1-ka$. Thus $\mathcal{E}_{\psi_n(a)}(I)=H_2(ka)$ and $\mathcal{E}_{\mathrm{W}_n}(I)=H_2(k/n)$. Every nontrivial bipartition has such a representative. Concavity of $H_2$, together with $H_2(0)=0$, gives
\begin{equation}\label{w-cut-concavity}
H_2(ka)=H_2\bigl(p_+k/n\bigr)\geq p_+H_2(k/n).
\end{equation}
Consequently, $p_+\mathcal{P}_{\mathrm{W}_n}\subseteq\mathcal{P}_{\psi_n(a)}$, whereas the failure branch contributes only the origin. Taking volumes gives the explicit monotonicity relation
\begin{equation}\label{w-average-monotonicity}
\mathcal{G}_n(\psi_n(a))\geq na\,\mathcal{G}_n(\mathrm{W}_n)
=\sum_{\mu=\pm}p_\mu\mathcal{G}_n(\psi_\mu).
\end{equation}
For $0<a<1/n$, strict concavity makes every cut inequality in Eq.~\eqref{w-cut-concavity} strict, so the average loss is strictly positive. At $a=1/n$ the filter is the identity on the only nonzero branch; the product-state endpoint $a=0$ is obtained by continuity.

For a concrete example, choose $a=1/[2(n-1)]$. Then $q=1/2$, $K_{+}=\operatorname{diag}\bigl(1,1/\sqrt{n-1}\bigr)$, and $p_+=n/[2(n-1)]$. Table~\ref{tab:locc-w} evaluates this same filter for three, four, and five qubits, and Fig.~\ref{fig:locc-w} shows the whole family $0\leq na\leq1$. In each case the successful branch has a larger measure than the input, while the average is smaller. The W-state vertices are the permutations of the increments $H_2(k/n)-H_2((k-1)/n)$, $1\leq k\leq n$, so their volumes follow directly from Appendix~\ref{app:volume}.

\begin{table}[t]
\caption{Explicit LOCC filtering at $a=1/[2(n-1)]$. The failed branch has zero measure, so the last column is the complete output average. Values use the unnormalized measure $\mathcal{G}_n$.}
\begin{ruledtabular}
\begin{tabular}{ccccc}
$n$ & $p_+$ & $\mathcal{G}_n(\psi_n)$ & $\mathcal{G}_n(\mathrm{W}_n)$ & $p_+\mathcal{G}_n(\mathrm{W}_n)$\\
\hline
$3$ & $3/4$ & $1.97197$ & $2.09326$ & $1.56995$\\
$4$ & $2/3$ & $1.48793$ & $1.67868$ & $1.11912$\\
$5$ & $5/8$ & $1.19478$ & $1.40875$ & $0.88047$\\
\end{tabular}
\end{ruledtabular}
\label{tab:locc-w}
\end{table}

\section{Bipartite and tripartite reductions, and quadripartite caps}\label{app:explicit_volumes}

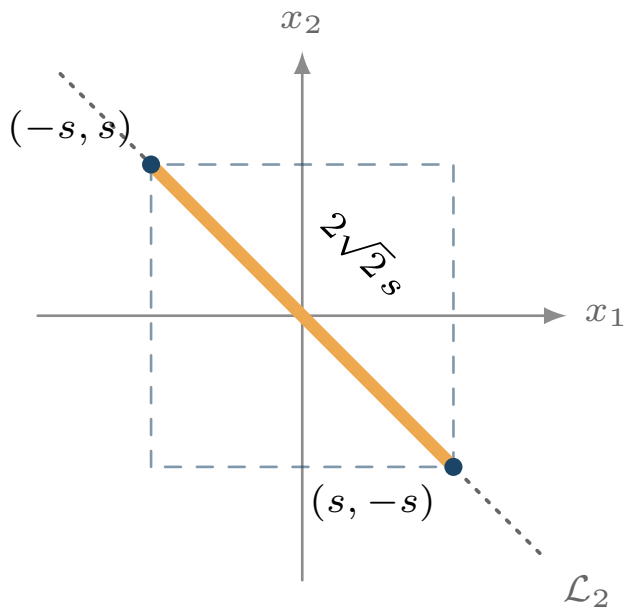
\begin{figure}[t]
\centering
\begin{tikzpicture}[
  x=1cm,y=1cm,line join=round,line cap=round,
  axis/.style={-latex,draw=black!45,line width=.5pt},
  axislab/.style={font=\scriptsize,text=black!60},
  slab/.style={dashed,draw=polyedge,draw opacity=.55,line width=.5pt},
  zeroline/.style={dotted,draw=black!60,line width=.7pt},
  seg/.style={draw=polyorange,line width=2.4pt}
]
\draw[axis] (-1.75,0) -- (1.75,0) node[axislab,anchor=west] {$x_1$};
\draw[axis] (0,-1.75) -- (0,1.75) node[axislab,anchor=south] {$x_2$};
\draw[slab] (-1,-1) rectangle (1,1);
\draw[zeroline] (-1.6,1.6) -- (1.6,-1.6) node[axislab,anchor=north west] {$\mathcal{L}_2$};
\draw[seg] (-1,1) -- (1,-1);
\fill[polyedge] (-1,1) circle[radius=1.7pt] (1,-1) circle[radius=1.7pt];
\node[font=\scriptsize,anchor=south east] at (-1,1) {$(-s,s)$};
\node[font=\scriptsize,anchor=north east] at (1,-1) {$(s,-s)$};
\node[font=\scriptsize,rotate=-45] at (0.42,0.42) {$2\sqrt2\,s$};
\end{tikzpicture}
\caption{Entropy base polytope of a bipartite pure state. The dashed square is $|x_i|\leq s$ with $s=\mathcal{S}(\varrho_1)$, and the dotted line is the zero-sum line $\mathcal{L}_2$. Their intersection $\mathcal{P}_\psi$ is the segment of length $2\sqrt2\,s$.}
\label{fig:2-polytope}
\end{figure}

\paragraph*{Two parties and the entanglement entropy.}
For a bipartite pure state $|\psi\rangle$, let $s\coloneqq\mathcal{E}_\psi(\{1\})=\mathcal{E}_\psi(\{2\})=\mathcal{S}(\varrho_1)$. The only cut constraint is $|x_1|\leq s$, so $\mathcal{P}_\psi$ is the intersection of the square $[-s,s]^2$ with the zero-sum line $\mathcal{L}_2=\{x\in\mathbbm{R}^2:x_1+x_2=0\}$,
\begin{equation}\label{bipartite-segment}
\mathcal{P}_\psi=\{(\xi,-\xi):-s\leq\xi\leq s\}.
\end{equation}
Its endpoints are $(-s,s)$ and $(s,-s)$, and its length is $\|(s,-s)-(-s,s)\|_2=2\sqrt{2}\,s$ (Fig.~\ref{fig:2-polytope}), which gives Eq.~\eqref{bipartite-measure}. In the bipartite setting, the measure therefore reduces to the entropy of entanglement up to a universal multiplicative factor. For local dimensions $d_1,d_2\geq2$, the reference polytope~\eqref{reference-polytope} is the segment with $|\xi|\leq\log_2\min\{d_1,d_2\}$, and the normalized measure reads
\begin{equation}\label{bipartite-normalized}
\widehat{\mathcal{G}}_2(\psi)
=\frac{\mathcal{S}(\varrho_1)}
{\log_2\min\{d_1,d_2\}}.
\end{equation}

\paragraph*{Three parties and the Heron formula.}
For nonnegative half-widths $s_1,s_2,s_3$, consider the box section $\mathcal{Q}(s)$ of Eq.~\eqref{box-section-set} in $\mathcal{L}_3$, with $T\coloneqq\sum_i s_i$. If $\ell_i\coloneqq\sqrt{s_i}$ are triangle side lengths, let $A_{\mathrm{H}}(\ell_1,\ell_2,\ell_3)$ be the Heron area. In Eq.~\eqref{box-section}, the pair terms are $(2s_i-T)_+^2$, one for each complementary singleton. Combining these with the singleton terms gives
\begin{equation}\label{three-box-area}
\frac{\Vol_2(\mathcal{Q}(s))}{\sqrt3}
=T^2-2\sum_i s_i^2+\sum_i(2s_i-T)_+^2.
\end{equation}
Since $16A_{\mathrm{H}}^2=T^2-2\sum_i s_i^2$ by Heron's formula,
\begin{equation}\label{heron-area}
16 A_{\mathrm{H}}^2
=\frac{\Vol_2(\mathcal{Q}(s))}{\sqrt3}
-\sum_{i=1}^3(2s_i-T)_+^2 .
\end{equation}
For a pure tripartite state $|\psi\rangle$, set $s_i\coloneqq\mathcal{E}_\psi(\{i\})$, so that $\mathcal{Q}(s)=\mathcal{Q}_\psi=\mathcal{P}_\psi$ by Appendix~\ref{app:geometric-truncation}. The marginal bound~\eqref{SMEI} gives $2s_i\leq T$ for every $i$, so the correction terms in Eqs.~\eqref{three-box-area} and~\eqref{heron-area} vanish. Since $\mathcal{G}_3(\psi)^2=\Vol_2(\mathcal{P}_\psi)$, Eq.~\eqref{three-box-area} proves Eq.~\eqref{tripartite-measure}. Equivalently, $\mathcal{G}_3(\psi)=4\cdot3^{1/4}A_{\mathrm{H}}(\sqrt{s_1},\sqrt{s_2},\sqrt{s_3})$. Thus the tripartite measure is proportional to the Heron area of the triangle whose side lengths are the square roots of the three singleton cut entropies. This identity holds for arbitrary finite local dimensions.

On a general pure-state cut $I\,|\,\bar{I}$, use the concurrence $\mathcal{C}_I$ of Eq.~\eqref{cut-concurrence}. On a one-qubit cut the Schmidt rank is at most two, and this is Wootters' pure-state concurrence for that rank \cite{Wootters98}. Write $\mathcal{C}_i\coloneqq\mathcal{C}_{\{i\}}$. For the three-qubit concurrence triangle of Ref.~\cite{XE21}, $\ell_i=\mathcal{C}_i^2$, so the half-widths are $s_i=\mathcal{C}_i^4$. Their published concurrence fill obeys $F_{123}^2=(16/3)A_{\mathrm{H}}^2$. Equation~\eqref{heron-area} gives
\begin{equation}\label{concurrence-fill}
F_{123}^2=\frac13\biggl(
\frac{\Vol_2(\mathcal{Q}(s))}{\sqrt3}
-\sum_{i=1}^3(2s_i-T)_+^2\biggr).
\end{equation}
The correction in Eq.~\eqref{concurrence-fill} accounts for cases in which one squared side exceeds the sum of the other two squared sides. The concurrence fill is not an entanglement monotone: an explicit counterexample shows that it can increase on average under LOCC \cite{GLC23}. By contrast, $\mathcal{G}_3(\psi)$ is nonincreasing on average under LOCC for arbitrary tripartite pure states with arbitrary finite local dimensions, and its convex-roof extension retains this property for mixed states.

To recover the triangle-area monotones of Ref.~\cite{GLWXZLC24}, let $\mathfrak{e}_i$ denote the three cut values of a subadditive bipartite entanglement monotone, and distinguish the triangle side lengths $\ell_i\coloneqq\mathfrak{e}_i^\alpha$ from the half-widths $s_i\coloneqq\ell_i^2=\mathfrak{e}_i^{2\alpha}$. For $0<\alpha\leq1/2$, subadditivity of the power $2\alpha$ gives $s_i\leq\sum_{j\ne i}s_j$, while its concavity ensures average LOCC monotonicity of each $s_i$. The slab argument in the proof of Theorem~\ref{thm:gme} and the Brunn--Minkowski inequality then establish average LOCC monotonicity of $\Vol_2(\mathcal{Q}(s))^{1/2}$. Since the correction in Eq.~\eqref{heron-area} vanishes, the same holds for $A_{\mathrm{H}}$, which is faithful whenever the underlying cut monotone is faithful. In particular, choosing $\mathfrak{e}_i=\mathcal{C}_i^2$ and $\alpha=1/2$ gives $\ell_i=\mathcal{C}_i$ and $s_i=\mathcal{C}_i^2$, yielding the LOCC-monotone concurrence area \cite{JTGFLQ23,GLWXZLC24}. This differs from the concurrence fill of Ref.~\cite{XE21}, whose triangle has side lengths $\ell_i=\mathcal{C}_i^2$ and therefore corresponds to $s_i=\mathcal{C}_i^4$.

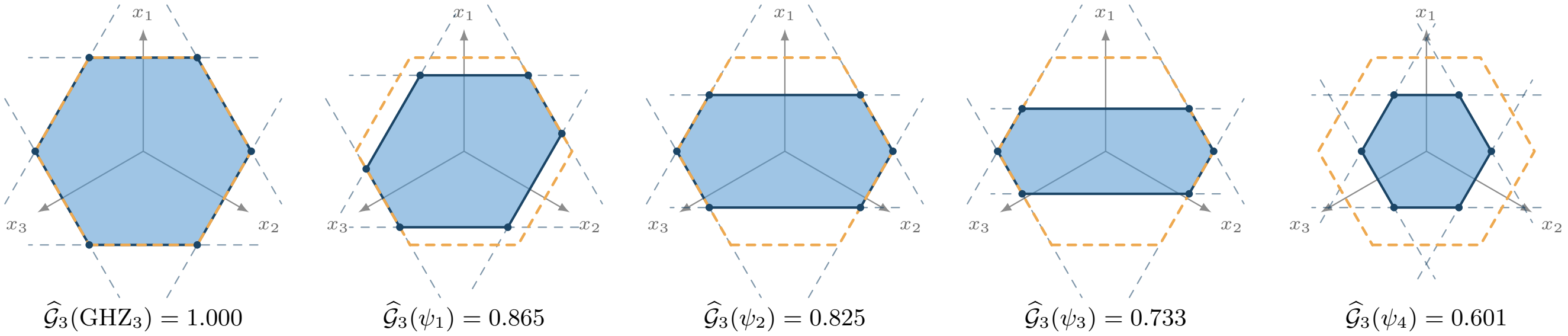
\begin{figure*}[t]
\centering
\resizebox{\textwidth}{!}{%
\begin{tikzpicture}[
  x=1cm,y=1cm,line join=round,line cap=round,
  axis/.style={-latex,draw=black!45,line width=.5pt},
  axislab/.style={font=\scriptsize,text=black!60},
  slab/.style={dashed,draw=polyedge,draw opacity=.55,line width=.5pt},
  ref/.style={dashed,draw=polyorange,line width=1pt},
  body/.style={fill=polyblue,fill opacity=.55,draw=polyedge,line width=.9pt}
]
\path[use as bounding box] (0,-2.4) rectangle (21.0,2.05);
\begin{scope}[shift={(2.10,0)}]
\draw[axis] (0,0) -- (0.0000,1.6000) node[axislab,anchor=south] {$x_1$};
\draw[axis] (0,0) -- (1.3856,-0.8000) node[axislab,anchor=north west] {$x_2$};
\draw[axis] (0,0) -- (-1.3856,-0.8000) node[axislab,anchor=north east] {$x_3$};
\draw[slab] (1.5000,1.2247) -- (-1.5000,1.2247);
\draw[slab] (1.5000,-1.2247) -- (-1.5000,-1.2247);
\draw[slab] (0.3107,-1.9114) -- (1.8107,0.6867);
\draw[slab] (-1.8107,-0.6867) -- (-0.3107,1.9114);
\draw[slab] (-1.8107,0.6867) -- (-0.3107,-1.9114);
\draw[slab] (0.3107,1.9114) -- (1.8107,-0.6867);
\path[body] (-0.7071,-1.2247) -- (0.7071,-1.2247) -- (1.4142,0.0000) -- (0.7071,1.2247) -- (-0.7071,1.2247) -- (-1.4142,0.0000) -- cycle;
\path[ref] (-0.7071,-1.2247) -- (0.7071,-1.2247) -- (1.4142,0.0000) -- (0.7071,1.2247) -- (-0.7071,1.2247) -- (-1.4142,0.0000) -- cycle;
\foreach \p in {(-0.7071,-1.2247),(0.7071,-1.2247),(1.4142,0.0000),(0.7071,1.2247),(-0.7071,1.2247),(-1.4142,0.0000)} \fill[polyedge] \p circle[radius=1.4pt];
\node[font=\small,anchor=north] at (0,-1.85) {$\widehat{\mathcal{G}}_3(\mathrm{GHZ}_3)=1.000$};
\end{scope}
\begin{scope}[shift={(6.30,0)}]
\draw[axis] (0,0) -- (0.0000,1.6000) node[axislab,anchor=south] {$x_1$};
\draw[axis] (0,0) -- (1.3856,-0.8000) node[axislab,anchor=north west] {$x_2$};
\draw[axis] (0,0) -- (-1.3856,-0.8000) node[axislab,anchor=north east] {$x_3$};
\draw[slab] (1.5000,0.9936) -- (-1.5000,0.9936);
\draw[slab] (1.5000,-0.9936) -- (-1.5000,-0.9936);
\draw[slab] (0.1105,-1.7958) -- (1.6105,0.8022);
\draw[slab] (-1.6105,-0.8022) -- (-0.1105,1.7958);
\draw[slab] (-1.8107,0.6867) -- (-0.3107,-1.9114);
\draw[slab] (0.3107,1.9114) -- (1.8107,-0.6867);
\path[body] (-1.2808,-0.2311) -- (-0.8406,-0.9936) -- (0.5737,-0.9936) -- (1.2808,0.2311) -- (0.8406,0.9936) -- (-0.5737,0.9936) -- cycle;
\path[ref] (-0.7071,-1.2247) -- (0.7071,-1.2247) -- (1.4142,0.0000) -- (0.7071,1.2247) -- (-0.7071,1.2247) -- (-1.4142,0.0000) -- cycle;
\foreach \p in {(-1.2808,-0.2311),(-0.8406,-0.9936),(0.5737,-0.9936),(1.2808,0.2311),(0.8406,0.9936),(-0.5737,0.9936)} \fill[polyedge] \p circle[radius=1.4pt];
\node[font=\small,anchor=north] at (0,-1.85) {$\widehat{\mathcal{G}}_3(\psi_1)=0.865$};
\end{scope}
\begin{scope}[shift={(10.50,0)}]
\draw[axis] (0,0) -- (0.0000,1.6000) node[axislab,anchor=south] {$x_1$};
\draw[axis] (0,0) -- (1.3856,-0.8000) node[axislab,anchor=north west] {$x_2$};
\draw[axis] (0,0) -- (-1.3856,-0.8000) node[axislab,anchor=north east] {$x_3$};
\draw[slab] (1.5000,0.7359) -- (-1.5000,0.7359);
\draw[slab] (1.5000,-0.7359) -- (-1.5000,-0.7359);
\draw[slab] (0.3107,-1.9114) -- (1.8107,0.6867);
\draw[slab] (-1.8107,-0.6867) -- (-0.3107,1.9114);
\draw[slab] (-1.8107,0.6867) -- (-0.3107,-1.9114);
\draw[slab] (0.3107,1.9114) -- (1.8107,-0.6867);
\path[body] (-0.9893,-0.7359) -- (0.9893,-0.7359) -- (1.4142,0.0000) -- (0.9893,0.7359) -- (-0.9893,0.7359) -- (-1.4142,0.0000) -- cycle;
\path[ref] (-0.7071,-1.2247) -- (0.7071,-1.2247) -- (1.4142,0.0000) -- (0.7071,1.2247) -- (-0.7071,1.2247) -- (-1.4142,0.0000) -- cycle;
\foreach \p in {(-0.9893,-0.7359),(0.9893,-0.7359),(1.4142,0.0000),(0.9893,0.7359),(-0.9893,0.7359),(-1.4142,0.0000)} \fill[polyedge] \p circle[radius=1.4pt];
\node[font=\small,anchor=north] at (0,-1.85) {$\widehat{\mathcal{G}}_3(\psi_2)=0.825$};
\end{scope}
\begin{scope}[shift={(14.70,0)}]
\draw[axis] (0,0) -- (0.0000,1.6000) node[axislab,anchor=south] {$x_1$};
\draw[axis] (0,0) -- (1.3856,-0.8000) node[axislab,anchor=north west] {$x_2$};
\draw[axis] (0,0) -- (-1.3856,-0.8000) node[axislab,anchor=north east] {$x_3$};
\draw[slab] (1.5000,0.5567) -- (-1.5000,0.5567);
\draw[slab] (1.5000,-0.5567) -- (-1.5000,-0.5567);
\draw[slab] (0.3107,-1.9114) -- (1.8107,0.6867);
\draw[slab] (-1.8107,-0.6867) -- (-0.3107,1.9114);
\draw[slab] (-1.8107,0.6867) -- (-0.3107,-1.9114);
\draw[slab] (0.3107,1.9114) -- (1.8107,-0.6867);
\path[body] (-1.0928,-0.5567) -- (1.0928,-0.5567) -- (1.4142,0.0000) -- (1.0928,0.5567) -- (-1.0928,0.5567) -- (-1.4142,0.0000) -- cycle;
\path[ref] (-0.7071,-1.2247) -- (0.7071,-1.2247) -- (1.4142,0.0000) -- (0.7071,1.2247) -- (-0.7071,1.2247) -- (-1.4142,0.0000) -- cycle;
\foreach \p in {(-1.0928,-0.5567),(1.0928,-0.5567),(1.4142,0.0000),(1.0928,0.5567),(-1.0928,0.5567),(-1.4142,0.0000)} \fill[polyedge] \p circle[radius=1.4pt];
\node[font=\small,anchor=north] at (0,-1.85) {$\widehat{\mathcal{G}}_3(\psi_3)=0.733$};
\end{scope}
\begin{scope}[shift={(18.90,0)}]
\draw[axis] (0,0) -- (0.0000,1.6000) node[axislab,anchor=south] {$x_1$};
\draw[axis] (0,0) -- (1.3856,-0.8000) node[axislab,anchor=north west] {$x_2$};
\draw[axis] (0,0) -- (-1.3856,-0.8000) node[axislab,anchor=north east] {$x_3$};
\draw[slab] (1.5000,0.7359) -- (-1.5000,0.7359);
\draw[slab] (1.5000,-0.7359) -- (-1.5000,-0.7359);
\draw[slab] (-0.1127,-1.6670) -- (1.3873,0.9311);
\draw[slab] (-1.3873,-0.9311) -- (0.1127,1.6670);
\draw[slab] (-1.3873,0.9311) -- (0.1127,-1.6670);
\draw[slab] (-0.1127,1.6670) -- (1.3873,-0.9311);
\path[body] (-0.4249,-0.7359) -- (0.4249,-0.7359) -- (0.8498,-0.0000) -- (0.4249,0.7359) -- (-0.4249,0.7359) -- (-0.8498,0.0000) -- cycle;
\path[ref] (-0.7071,-1.2247) -- (0.7071,-1.2247) -- (1.4142,0.0000) -- (0.7071,1.2247) -- (-0.7071,1.2247) -- (-1.4142,0.0000) -- cycle;
\foreach \p in {(-0.4249,-0.7359),(0.4249,-0.7359),(0.8498,-0.0000),(0.4249,0.7359),(-0.4249,0.7359),(-0.8498,0.0000)} \fill[polyedge] \p circle[radius=1.4pt];
\node[font=\small,anchor=north] at (0,-1.85) {$\widehat{\mathcal{G}}_3(\psi_4)=0.601$};
\end{scope}
\end{tikzpicture}%
}
\caption{Three-qubit entropy base polytopes at a common scale for $|\mathrm{GHZ}_3\rangle$ and the states of Eq.~\eqref{three-qubit-states}, ordered by decreasing~$\widehat{\mathcal{G}}_3$. Thin dashed blue lines are the singleton bounds $x_i=\pm s_i$, and gray arrows are the projected coordinate axes. The dashed orange hexagon is the reference polytope $\mathcal{P}_{\mathrm{ref}}$, which coincides with $\mathcal{P}_{\mathrm{GHZ}_3}$, so $\widehat{\mathcal{G}}_3$ is the square root of the enclosed area fraction.}
\label{fig:3-polytopes}
\end{figure*}
\paragraph*{Three-qubit examples.}
We compare the polytope measure with the minimum squared concurrence and the concurrence fill on $|\mathrm{GHZ}_3\rangle$ and the four states
\begin{equation}\label{three-qubit-states}
\begin{aligned}
|\psi_1\rangle&=\tfrac12\bigl(|100\rangle+|010\rangle\bigr)+\tfrac{1}{\sqrt2}\,|001\rangle,\\
|\psi_2\rangle&=\tfrac12\bigl(|000\rangle+|100\rangle\bigr)+\tfrac{1}{\sqrt2}\,|111\rangle,\\
|\psi_3\rangle&=\tfrac{1}{\sqrt2}\bigl(\sin\tfrac{\pi}{5}\,|000\rangle+\cos\tfrac{\pi}{5}\,|100\rangle+|111\rangle\bigr),\\
|\psi_4\rangle&=\cos\tfrac{\pi}{8}\,|000\rangle+\sin\tfrac{\pi}{8}\,|111\rangle,
\end{aligned}
\end{equation}
labeled in decreasing order of the polytope measure. The states $|\psi_2\rangle$, $|\psi_3\rangle$, and $|\psi_4\rangle$ are the examples of Ref.~\cite{XE21}, where they are labeled $|\psi_3\rangle$, $|\psi_1\rangle$, and $|\psi_2\rangle$, respectively. Figure~\ref{fig:3-polytopes} shows their polytopes, and Table~\ref{tab:three-qubit} lists the values. The minimum squared concurrence ranks $|\psi_4\rangle$ above $|\psi_3\rangle$ and assigns the same value $0.5$ to $|\psi_2\rangle$ and $|\psi_4\rangle$. The concurrence fill and the polytope measure rank all five states in the same order, so both rank $|\psi_3\rangle$ above $|\psi_4\rangle$ and distinguish $|\psi_2\rangle$ from $|\psi_4\rangle$; the polytope measure attains this order while remaining an LOCC monotone. The two measures are nevertheless not equivalent: the polytope measure is built from the von Neumann entropies of the one-qubit marginals and the concurrence fill from their linear entropies, and their orders differ for some pairs of states. For equal singleton entropies $s_i=s$, Eq.~\eqref{tripartite-measure} gives $\widehat{\mathcal{G}}_3=s$, so $\widehat{\mathcal{G}}_3(\psi_4)=H_2(\cos^2\tfrac{\pi}{8})$.

\begin{table}[t]
\caption{Three-qubit comparison for the states of Fig.~\ref{fig:3-polytopes}. The singleton entropies $s_i$ are in bits, $\min_i\mathcal{C}_i^2$ uses Eq.~\eqref{cut-concurrence}, and $F_{123}$ is the concurrence fill of Ref.~\cite{XE21}. Here $H_2(1/4)\simeq0.811$, $H_2(\cos^2\tfrac{\pi}{8})\simeq0.601$, and $H_2(\sin^2\tfrac{\pi}{10})\simeq0.455$.}
\begin{ruledtabular}
\begin{tabular}{lcccc}
State & $(s_1,s_2,s_3)$ & $\min_i\mathcal{C}_i^2$ & $F_{123}$ & $\widehat{\mathcal{G}}_3$\\
\hline
$|\mathrm{GHZ}_3\rangle$ & $(1,1,1)$ & $1$ & $1$ & $1$\\
$|\psi_1\rangle$ & $(0.811,0.811,1)$ & $0.750$ & $0.645$ & $0.865$\\
$|\psi_2\rangle$ & $(0.601,1,1)$ & $0.500$ & $0.559$ & $0.825$\\
$|\psi_3\rangle$ & $(0.455,1,1)$ & $0.345$ & $0.393$ & $0.733$\\
$|\psi_4\rangle$ & $(0.601,0.601,0.601)$ & $0.500$ & $0.250$ & $0.601$\\
\end{tabular}
\end{ruledtabular}
\label{tab:three-qubit}
\end{table}


\paragraph*{Balanced-cut caps.}
For $n=4$, Eq.~\eqref{SMEI} gives $T-2s_i\geq0$, and the terms of Eq.~\eqref{box-section} with $|J|\geq3$ vanish. For $I\in\mathcal{B}$, let $\delta_I=\sum_{i\in I}s_i-\sum_{i\in\bar{I}}s_i$ be the imbalance between the singleton entropies on the two sides of the cut. The terms with $J=I$ and $J=\bar{I}$ are $(-\delta_I)_+^3$ and $(\delta_I)_+^3$, and their sum is $|\delta_I|^3$. Hence the starting volume is
\begin{equation}\label{four-box-section}
3\Vol_3(\mathcal{Q}_\psi)=T^3-\sum_i(T-2s_i)^3+
\sum_{I\in\mathcal{B}}|\delta_I|^3.
\end{equation}
Use the orthonormal coordinates $u\coloneqq x_1+x_2$, $v\coloneqq x_1+x_3$, and $w\coloneqq x_1+x_4$ on $\mathcal{L}_4$. For example, $u+v=x_1-x_4$ and $u-v=x_2-x_3$, so for $x\in\mathcal{Q}_\psi$,
\begin{equation}\label{disjoint-caps}
|u|+|v|\leq\max(s_1+s_4,s_2+s_3)\leq t_{12}+t_{13}.
\end{equation}
The second inequality is the weak-monotonicity step used in the proof of the quadripartite two-marginal triangle inequality in Ref.~\cite{Gharahi26}. On parties $1,2,4$, it gives $s_1+s_4\leq \mathcal{E}_\psi(\{1,2\})+\mathcal{E}_\psi(\{2,4\})=t_{12}+t_{13}$ by purity. On parties $1,2,3$, it gives $s_2+s_3\leq t_{12}+t_{13}$. Relabeling gives the bounds for the other coordinate pairs. Thus the caps removed by different balanced cuts have disjoint interiors.

For $I=\{i,j\}$ with complement $\{k,l\}$, set $a\coloneqq s_i+s_j$, $b\coloneqq s_k+s_l$, and $t\coloneqq t_I$. The Araki--Lieb inequality \cite{AL70} gives $t\geq\max(|s_i-s_j|,|s_k-s_l|)$, and Eq.~\eqref{SMEI} gives $t\leq\min(a,b)$. In the cap $r>t$, where $r\coloneqq x_i+x_j$, the slice at $r$ has area $2(a-r)(b-r)$ in the orthonormal coordinates $(x_i-x_j)/\sqrt2$ and $(x_k-x_l)/\sqrt2$. The two caps for the cut have total volume
\begin{equation}\label{cap-volume}
4\int_t^{\min(a,b)}(a-r)(b-r)\,dr.
\end{equation}
In this notation $\delta_I=a-b$ and $\eta_I=T/2-t_I=(a+b)/2-t$, and the contribution of the cut after subtracting its caps from Eq.~\eqref{four-box-section} is $3\eta_I\delta_I^2-4\eta_I^3$ in $3\Vol_3(\mathcal{P}_\psi)$. Summing gives Eq.~\eqref{four-volume}. For equal singleton entropies $s_i=s$, one has $T=4s$, $\eta_I=2s-t_I$, and $\delta_I=0$, so Eq.~\eqref{four-volume} reduces to
\begin{equation}\label{equal-singletons}
\mathcal{G}_4(\psi)^3=\frac{4}{3}\Bigl((2s)^3
-\sum_{I\in\mathcal{B}}(2s-t_I)^3\Bigr).
\end{equation}

\paragraph*{Four-qubit maximum.}
Averaging $\mathcal{E}_\psi$ over all $24$ qubit permutations gives a profile $\bar{\mathcal{E}}$ with singleton value $\bar{s}\coloneqq\tfrac14\sum_i s_i$ and balanced value $\bar{t}\coloneqq\tfrac13\sum_{I\in\mathcal{B}}t_I$. By Eq.~\eqref{minkowski-sum}, $\mathcal{P}(\bar{\mathcal{E}})$ is the average of the $24$ permuted polytopes, each isometric to $\mathcal{P}_\psi$. The Brunn--Minkowski inequality \cite{Gardner02} therefore gives $\Vol_3\bigl(\mathcal{P}(\bar{\mathcal{E}})\bigr)^{1/3}\geq\mathcal{G}_4(\psi)$. The singleton bound gives $\bar{s}\leq1$, and Theorem~1 of Ref.~\cite{Lewis26} gives $\bar{t}\leq t_*\coloneqq1+\tfrac{1}{2}\log_2 3$. The profile $\bar{\mathcal{E}}$ is thus bounded cutwise by the profile of $|\mathrm{HS}_4\rangle$, which implies $\mathcal{P}(\bar{\mathcal{E}})\subseteq\mathcal{P}_{\mathrm{HS}_4}$ and Eq.~\eqref{four-qubit-maximum}, with the value of the right-hand side given by Eq.~\eqref{equal-singletons}. If equality holds in Eq.~\eqref{four-qubit-maximum}, then $\mathcal{P}(\bar{\mathcal{E}})$ and $\mathcal{P}_{\mathrm{HS}_4}$ have equal volume. A proper closed convex subset of a full-dimensional convex body has strictly smaller volume, so $\mathcal{P}(\bar{\mathcal{E}})=\mathcal{P}_{\mathrm{HS}_4}$, and Eq.~\eqref{cut-support} gives $\bar{t}=t_*$. The equality case of Theorem~1 in Ref.~\cite{Lewis26} then identifies $|\psi\rangle$ with $|\mathrm{HS}_4\rangle$ or its complex conjugate up to local unitaries. Conversely, local unitaries and complex conjugation preserve all cut entropies, so these states attain the bound.

\section{Tensor products and entanglement networks}\label{app:products}

Suppose the parties split into disjoint groups $B_1,\ldots,B_r$ and $|\psi\rangle=\bigotimes_{\alpha=1}^r|\psi_{B_\alpha}\rangle$, where no factor splits further across its parties. Zero entropy across each block cut forces $x(B_\alpha)=0$ throughout $\mathcal{P}_\psi$. Within these subspaces, entropy additivity gives
\begin{equation}\label{factor-polytope}
\mathcal{P}_\psi=\prod_{\alpha=1}^r\mathcal{P}_{\psi_{B_\alpha}}.
\end{equation}
Indeed, the cut entropy for any subset is the sum of its cut entropies within the blocks, so a product of feasible block vectors is feasible globally. Conversely, the inequalities for subsets of a single block impose precisely that block's polytope constraints. The block subspaces are mutually orthogonal. Each nonsingleton factor is GME on its parties and, by Theorem~\ref{thm:gme}, has dimension $|B_\alpha|-1$; a singleton contributes a point. Hence $\dim\mathcal{P}_\psi=\sum_\alpha(|B_\alpha|-1)=n-r$. The zero-entropy cuts are exactly unions of entire blocks.

For the networks of the main text, each edge state is a two-block product of the form above, so its polytope is the segment $\{\xi(\mathbf{e}_i-\mathbf{e}_j):|\xi|\leq w_e\}$. Entropy additivity and Eq.~\eqref{minkowski-sum} make $\mathcal{P}_{\psi_\Gamma}$ the Minkowski sum of these segments, a graphical zonotope. The zonotope volume formula sums the volumes of the parallelotopes generated by $n-1$ of the segments. Only spanning trees contribute, since $n-1$ edges give linearly independent directions exactly when they form a spanning tree. For the incidence matrix $B_\tau$ of a tree, deleting any row gives determinant $\pm1$, and the Cauchy--Binet formula yields $\det(B_\tau^{\mathsf T}B_\tau)=n$. Each tree therefore contributes $2^{n-1}\sqrt n\prod_{e\in\tau}w_e$, which proves the first equality in Eq.~\eqref{network-volume}. The graph formed by edges with $w_e>0$ is connected exactly when every bipartition crosses an entangled edge, so Eq.~\eqref{network-volume} identifies positive volume with GME for this family.

\section{Haar-random qubit states}\label{app:random}

\begin{figure*}[t]
\centering
\includegraphics[width=\textwidth]{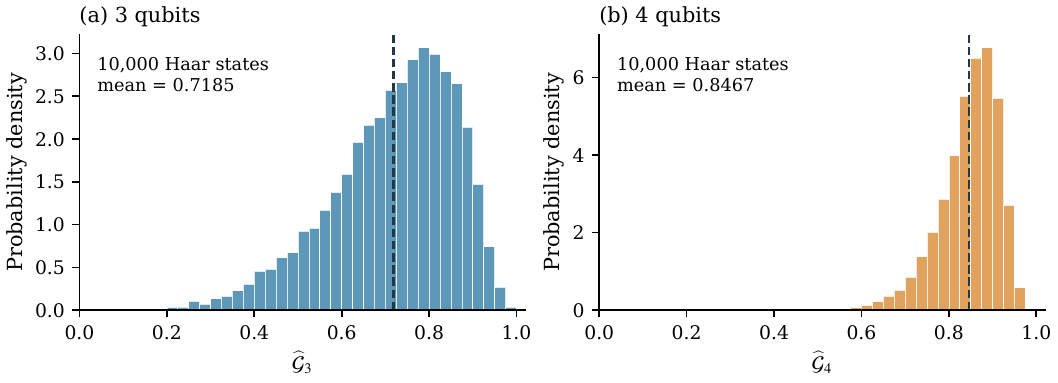}
\caption{Empirical distributions of $\widehat{\mathcal{G}}_n$ for $10\,000$ independent Haar-random pure states at each party number. Histograms use common bin width $0.025$ and are normalized to unit area. Dashed vertical lines mark the sample means.}
\label{fig:haar}
\end{figure*}

To examine the measure away from symmetric examples, we generated $10\,000$ independent Haar-distributed pure states for each of $n=3$ and $n=4$. Each sample was obtained by normalizing a vector in $\mathbbm{C}^{2^n}$ with independent standard-normal real and imaginary components, which gives the unitarily invariant distribution \cite{ZS01}. Table~\ref{tab:haar} reports the normalized measure~\eqref{normalized-measure}; the reference volumes are $3\sqrt3$ for three qubits and $32/3$ for four qubits. Figure~\ref{fig:haar} shows the empirical distributions. These are finite-sample statistics, not extremal bounds or an optimization over states.

\begin{table}[b]
\caption{Normalized polytope measure for $10\,000$ Haar-random states at each party number. The standard deviation describes the sample distribution; the reported ranges are observed sample ranges.}
\begin{ruledtabular}
\begin{tabular}{lcc}
Statistic & Three qubits & Four qubits\\
\hline
Mean & $0.71854$ & $0.84672$\\
Standard deviation & $0.14078$ & $0.06662$\\
Minimum & $0.15850$ & $0.47729$\\
5th percentile & $0.44897$ & $0.71991$\\
Median & $0.74091$ & $0.85808$\\
95th percentile & $0.90789$ & $0.93500$\\
Maximum & $0.98815$ & $0.98029$\\
\end{tabular}
\end{ruledtabular}
\label{tab:haar}
\end{table}

Every sample was evaluated in two independent ways: with the closed formulas, Eq.~\eqref{tripartite-measure} for three qubits and Eq.~\eqref{four-volume} for four, and with the general construction of Appendix~\ref{app:volume}, namely the convex hull of the greedy vertices projected onto an orthonormal basis of $\mathcal{L}_n$. Their agreement checks both the closed formulas and the implementation. The largest absolute discrepancies in volume were $4.4\times10^{-12}$ and $1.1\times10^{-11}$, respectively. For the first $100$ samples of each size, summing simplex volumes by the Gram formula agreed with the hull volume to within $7.1\times10^{-15}$. All sampled polytopes had positive volume. The four-qubit sample is more concentrated toward large normalized values than the three-qubit sample; this comparison concerns the two Haar ensembles and their dimension-dependent reference normalizations.

The code~\cite{GharahiCode26} records the full state vectors and cut entropies. It uses NumPy's PCG64 generator with seeds $20261117$ and $20261118$, respectively, discards density-matrix eigenvalues at or below $10^{-14}$, identifies duplicate vertices after rounding to $12$ decimal places, and uses an absolute singular-value threshold $10^{-10}$ for rank. These tolerances specify the numerical implementation; the analytic construction itself is exact.


\end{document}